\documentclass[aps,prb,reprint,10pt,letterpaper,floatfix,amsmath,amssymb,longbibliography,superscriptaddress]{revtex4-2}
\usepackage[T1]{fontenc}
\usepackage{lmodern,amsthm,bm,amsfonts}
\usepackage{graphicx,booktabs,array,tabularx}
\usepackage{xcolor,microtype}
\usepackage[colorlinks=true,linkcolor=blue!50!black,citecolor=blue!50!black,urlcolor=blue!50!black]{hyperref}
\usepackage{braket}
\newcommand{\Tr}{\operatorname{Tr}}
\newcommand{\Astar}{A^{\ast}}
\newcommand{\Wone}{W_1^{\mathrm{Q}}}
\newcommand{\id}{\mathbb{I}}
\newcommand{\ie}{i.e.}

\newcounter{sfig}

\newcommand{\splitbegin}[1]{\refstepcounter{figure}\label{#1}\setcounter{sfig}{0}\renewcommand{\thefigure}{\arabic{figure}\alph{sfig}}\renewcommand{\theHfigure}{\arabic{figure}\alph{sfig}}}
\newcommand{\splitend}{\renewcommand{\thefigure}{\arabic{figure}}\renewcommand{\theHfigure}{\arabic{figure}}}
\newcommand{\scaption}[1]{\stepcounter{sfig}\addtocounter{figure}{-1}\caption{#1}}
\begin{document}

\title{Operator content of the quantum Wasserstein distance between neighbouring many-body ground states}

\author{Ayman Aziz}
\email{ayman_20221019@iisertirupati.ac.in}
\affiliation{Indian Institute of Science Education and Research Tirupati, Andhra Pradesh, India}
\affiliation{The Institute of Mathematical Sciences, Chennai, Tamil Nadu, India}
\affiliation{Homi Bhabha National Institute, Training School Complex, Anushakti Nagar, Mumbai 400094, India}

\author{S. R. Hassan}
\email{shassan@imsc.res.in}
\affiliation{The Institute of Mathematical Sciences, Chennai, Tamil Nadu, India}
\affiliation{Homi Bhabha National Institute, Training School Complex, Anushakti Nagar, Mumbai 400094, India}

\begin{abstract}
Two neighbouring ground states have a single fidelity, yet their expectation values can change across many operator sectors. We resolve the order-one quantum Wasserstein distance, $\Wone$, into the signed contributions of Pauli strings to the expectation difference of an optimal observable. We compute the ground states by exact diagonalisation and the observable numerically, for finite Heisenberg and half-filled Hubbard lattices. On the $3\times4$ Heisenberg lattice, two- and four-body strings together carry less than $4\%$ of the squared Hilbert--Schmidt norm of the state change but $82.5$--$98.7\%$ of $\Wone$. A matched comparison on the $2\times4$ ladder shows a finer distinction. At four points along the coupling sweeps, the two-body share of the ground-state change exceeds that of every sampled symmetry- and fidelity-matched random direction by at least $24.9$ percentage points, while the combined two- and four-body shares overlap. On the $2\times6$ ladder the two-body separation persists, with a margin of at least $43.2$ percentage points. Along the frustrated ladder sweep, the operator composition changes sharply in the same coupling interval as the singlet-gap dip. These finite-lattice results show how the optimal observable resolves changes in the distribution of distinguishability among operator sectors of adjacent ground states.
\end{abstract}

\maketitle

\section{Introduction}
\label{sec:intro}

As the rung exchange of a spin ladder increases, the strongest singlet correlations move from leg bonds to rung bonds. Ground-state fidelity can locate the interval of greatest response along such a sweep \cite{Zanardi06,CVZ07,Gu10}. Fidelity, trace distance and relative entropy are, however, unitarily invariant: they state how far apart two states are, not through which operators they differ. A separate physical question concerns the observables that distinguish the states on either side of a step. Does most of the expectation difference come from two-spin exchange, or do correlations involving four or more spins contribute substantially? Expanding the density-matrix change $\Delta\rho$ in Pauli strings gives one reference distribution, the squared amplitudes grouped by operator size \cite{RSS18,NVH18,SL97}. To ask what an optimally distinguishing observable detects, one must also specify the constraint on that observable.

The order-one distance of De Palma, Marvian, Trevisan and Lloyd (DMTL) \cite{DMTL21} supplies such a constraint. It bounds the sensitivity of an observable to a change on any one lattice site, reduces to the Hamming distance on product states and is additive under tensor products. The distance has been used to learn many-body states and observables \cite{KDMLL22,RF24,RSOW24}, to bound variational quantum algorithms \cite{DMRF23} and to quantify bipartite entanglement through the distance to the separable states \cite{SCH26}; it has been linked to quantum chaos \cite{CH26} and extends to infinite lattices \cite{DT23}. Other quantum Wasserstein distances are built from Monge-type couplings \cite{ZS98}, free probability \cite{BV01}, quantum differential structures \cite{CM14,CM16,CGT18}, semiclassical and mean-field couplings \cite{GMP16,CGP20} and further coupling-based definitions \cite{DT21,FEJZ22,TP23,BPTV24}; the classical theory is reviewed in Refs.~\cite{Villani09,PC19}. In particular, critical scaling has been found in the Ising chain \cite{CF25} for an observable-dependent order-two quantity of the Golse--Mouhot--Paul type \cite{GMP16}, which raises the question of what information transport retains along a ground-state sweep.

An observable attaining the DMTL distance is a quantum Kantorovich potential (QKP). Its expectation difference is linear in its Pauli coefficients, so each string makes a signed contribution to the distance. Grouping those contributions by the sites they occupy defines a locality share $q_k$. Two features matter for its interpretation. The geometry already constrains observables site by site, and several observables can attain the same distance. We therefore compare changes of equal fidelity within a common symmetry sector and examine the sensitivity of the shares to the numerical optimiser.

We study the anisotropic spin-$\tfrac12$ Heisenberg model \cite{Manousakis91} on two open ladders, $2\times4$ and $2\times6$, and on a $3\times4$ lattice. Varying the vertical exchange provides a smooth crossover without frustration and a narrow response window when diagonal bonds compete with rung exchange. The half-filled Hubbard model \cite{Hubbard63,Arovas22} on $2\times2$ and $2\times3$ lattices provides a second test in which density and hopping operators contribute to the response. We distinguish physical fermionic support from support in the qubit encoding used to compute the distance.

Across these systems the optimal observables assign substantial distinguishability to sectors that carry little of the squared norm of $\Delta\rho$. The matched ladder comparison shows why those sectors must be resolved individually. On the $2\times4$ ladder, a random change can match the combined two- and four-body share of a ground-state change, even when the two-body shares are well separated. We then follow that redistribution along the coupling sweeps and resolve it by bond type and by plaquette. Section~\ref{sec:theory} defines the models, $\Wone$, the decomposition by operator support and the null model; Sec.~\ref{sec:method} describes the numerical method and its verification; Sec.~\ref{sec:results} presents the results; Secs.~\ref{sec:discussion} and~\ref{sec:conclusions} discuss and conclude.

\section{Framework}
\label{sec:theory}

\subsection{Models and lattices}
\label{sec:models}

Both models are studied on open $R\times C$ lattices with $N=RC$ sites. Each defines a one-parameter family of ground states $\ket{\psi_0(\lambda)}$ with $\rho(\lambda)=\ket{\psi_0(\lambda)}\bra{\psi_0(\lambda)}$.

\paragraph{Fermi--Hubbard model.}
\begin{equation}
\begin{aligned}
H_{\mathrm{FH}} ={}&
-t\sum_{\langle i,j\rangle,\sigma}
\left(c^\dagger_{i\sigma}c_{j\sigma}+\mathrm{h.c.}\right)\\
&+U\sum_i
\left(n_{i\uparrow}-\tfrac{1}{2}\right)
\left(n_{i\downarrow}-\tfrac{1}{2}\right),
\end{aligned}
\label{eq:FH}
\end{equation}
with $c^\dagger_{i\sigma}$ creating an electron of spin $\sigma$ on site $i$, $n_{i\sigma}=c^\dagger_{i\sigma}c_{i\sigma}$, and $\langle i,j\rangle$ nearest-neighbour bonds. We set $t=1$, sweep $\lambda=U$, and work at half filling, $N_\uparrow=N_\downarrow=N/2$, where the ground state for $U>0$ is a nondegenerate singlet. At large $U$ the low-energy physics reduces to a Heisenberg model with exchange $4t^2/U$ \cite{Arovas22}.

\paragraph{Anisotropic Heisenberg model.}
For spin-$\tfrac12$ moments $\mathbf S_i=\boldsymbol\sigma_i/2$,
\begin{equation}
H_{\mathrm H}=
J_x\!\!\sum_{\langle i,j\rangle_x}\!\mathbf S_i\!\cdot\!\mathbf S_j
+J_y\!\!\sum_{\langle i,j\rangle_y}\!\mathbf S_i\!\cdot\!\mathbf S_j
+J_2\!\!\sum_{\langle\!\langle i,j\rangle\!\rangle}\!\mathbf S_i\!\cdot\!\mathbf S_j ,
\label{eq:Heisenberg}
\end{equation}
with horizontal bonds, vertical bonds, and both diagonals of every elementary plaquette. We fix $J_x=1$, sweep $\lambda=J_y/J_x$, and take $J_2=0$ or $J_2=0.5$. At $\lambda=1$ and $J_2=0.5$ the couplings are those of the $J_1$--$J_2$ Heisenberg model at its strongly frustrated point \cite{RS10,QQ24}; on the $2\times C$ lattices this is the cross-coupled frustrated two-leg ladder, with leg coupling $J_x$ and rung coupling $J_y$: for $\lambda\to0$ the ground state approaches two decoupled chains, and for $\lambda\to\infty$ a product of rung singlets.

The sweep is discretised and we always compare adjacent ground states, $\Delta\rho_i=\rho(\lambda_{i+1})-\rho(\lambda_i)$.

\subsection{Pauli basis and locality}
\label{sec:pauli}

Spin sites are qubits. For the Hubbard model each site carries two qubits through the Jordan--Wigner map \cite{JW28}, so $N_q=2N$; for the Heisenberg model $N_q=N$. We use the Hilbert--Schmidt-orthonormal Pauli basis
\begin{equation}
G_{\bm\alpha}=2^{-N_q/2}\,P_{\bm\alpha},\quad
P_{\bm\alpha}=\bigotimes_{q=1}^{N_q}P_{\alpha_q},\quad
\Tr\!\left(G_{\bm\alpha}G_{\bm\beta}\right)=\delta_{\bm\alpha\bm\beta},
\label{eq:pauli-basis}
\end{equation}
with $P_{\alpha_q}\in\{\id,X,Y,Z\}$, and write $\Delta\rho_i=\sum_{\bm\alpha}\Delta r^{(i)}_{\bm\alpha}G_{\bm\alpha}$ with $\Delta r^{(i)}_{\bm\alpha}=\Tr[G_{\bm\alpha}\Delta\rho_i]$. All Hamiltonians and ground states are real, so only strings with an even number of $Y$ factors occur, and $\Tr\Delta\rho_i=0$ removes the identity.

For spins, the locality $k(\bm\alpha)$ of a string is its number of nonidentity factors. For fermions, $k$ is the number of lattice sites on which the corresponding fermionic operator acts, \ie, sites that carry a creation or annihilation operator or a density factor; Jordan--Wigner $Z$ strings are not counted, so every hop is a two-site operator.

\subsection{Distances as optimal observables}
\label{sec:geometries}

Every distance we use has the form
\begin{equation}
D_{\mathcal B}(\rho_i,\rho_{i+1})=\max_{A\in\mathcal B}\Tr\!\left(A\,\Delta\rho_i\right),
\label{eq:D-general}
\end{equation}
where $\mathcal B$ is a convex set of Hermitian observables. Expanding the maximiser $A^\ast=\sum_{\bm\alpha}c_{\bm\alpha}G_{\bm\alpha}$, orthonormality gives the exact decomposition
\begin{equation}
D_{\mathcal B}=\sum_{\bm\alpha}c_{\bm\alpha}\,\Delta r_{\bm\alpha},
\qquad
q_k=\frac{1}{D_{\mathcal B}}\sum_{\bm\alpha:k(\bm\alpha)=k}c_{\bm\alpha}\,\Delta r_{\bm\alpha},
\label{eq:qk}
\end{equation}
so that $\sum_kq_k=1$ and $q_k$ is the share of the distance carried by operators of locality $k$. The share $q_k$ can be negative, because components can contribute with opposite signs.

\paragraph{Unitarily invariant geometries.}
For the Hilbert--Schmidt ball $\mathcal B_{\mathrm{HS}}=\{A:\|A\|_F\le1\}$ the maximiser is $\Delta\rho_i/\|\Delta\rho_i\|_F$ and Eq.~\eqref{eq:qk} reduces to
\begin{equation}
d_k=\frac{\sum_{\bm\alpha:k(\bm\alpha)=k}|\Delta r_{\bm\alpha}|^2}{\sum_{\bm\alpha}|\Delta r_{\bm\alpha}|^2},
\label{eq:dk}
\end{equation}
the operator-size (Pauli-weight) distribution of the state change \cite{RSS18,NVH18}. For pure states $\|\Delta\rho_i\|_F^2=2(1-|\braket{\psi_0(\lambda_i)|\psi_0(\lambda_{i+1})}|^2)$, so $d_k$ is also a locality resolution of the fidelity distance. For the trace-norm ball $\{A:\|A\|_\infty\le1\}$ and two pure states, $\Delta\rho_i$ has rank two with eigenvalues $\pm\mu$, $\mu=(1-|\braket{\psi_0(\lambda_i)|\psi_0(\lambda_{i+1})}|^2)^{1/2}$. Every observable equal to $\pm1$ on the corresponding eigenvectors and of norm at most one on the kernel of $\Delta\rho_i$ is optimal. The canonical choice, the Helstrom observable $\mathrm{sign}(\Delta\rho_i)$ with $\mathrm{sign}(0)=0$, equals $\Delta\rho_i/\mu$, and its shares are again exactly $d_k$; other trace-norm optimisers can redistribute Pauli weight through their component on the kernel. The Hilbert--Schmidt geometry and the trace-norm geometry with its canonical optimiser therefore give the same locality decomposition of a pure-state change, the operator-size distribution, which treats all Pauli strings alike and follows their number at each $k$.

\paragraph{Lipschitz ($\Wone$) geometry.}
For the Lipschitz ball $\mathcal B_L=\{A:\|A\|_L\le1\}$, with \cite{DMTL21}
\begin{equation}
\|A\|_L=2\max_{s}\ \min_{A^{(s)}}\ \bigl\|A-\id_s\otimes A^{(s)}\bigr\|_\infty ,
\label{eq:Lipschitz}
\end{equation}
Eq.~\eqref{eq:D-general} is the dual form of the DMTL distance, $D_{\mathcal B_L}=\Wone$. Here $s$ runs over lattice sites, $A^{(s)}$ acts on all sites except $s$, and for the Hubbard model a site is the four-dimensional space of its two qubits. The maximiser $\Astar_i$ is the QKP of the pair. Its Pauli coefficients $c^{(i)}_{\bm\alpha}$ define, besides $q_k$, the norm shares of the QKP itself,
\begin{equation}
w_k^{(i)}=\frac{\sum_{\bm\alpha:k(\bm\alpha)=k}|c^{(i)}_{\bm\alpha}|^2}{\sum_{\bm\alpha\neq0}|c^{(i)}_{\bm\alpha}|^2}.
\label{eq:wk}
\end{equation}
In the rest of the paper $q_k$ refers to the $\Wone$ geometry.

The Lipschitz constraint limits the sensitivity at each site. Writing $A=\sum_{\bm\alpha}a_{\bm\alpha}P_{\bm\alpha}$ and choosing $A^{(s)}$ in Eq.~\eqref{eq:Lipschitz} as the part of $A$ that acts trivially on $s$ gives
\begin{equation}
\|A\|_L\le2\max_s\sum_{\bm\alpha:\,s\in\mathrm{supp}\,\bm\alpha}|a_{\bm\alpha}| .
\label{eq:Lip-budget}
\end{equation}
For any nonidentity Pauli string $P_{\bm\alpha}$, the exact seminorm is $\|P_{\bm\alpha}\|_L=2$ at every weight. In Eq.~\eqref{eq:Lip-budget}, a coefficient enters the sum at each site in its support. Keeping every site sum below $1/2$ therefore gives a sufficient condition for feasibility. The bound helps explain why the geometry is sensitive to combinations of strings. Determining how much distinguishability actually falls in a given sector requires the state pair as well.

\paragraph{Null model.}
For an adjacent pair with fidelity $F=|\braket{\psi_0(\lambda_i)|\psi_0(\lambda_{i+1})}|$ we replace the second state by
\begin{equation}
\ket{\tilde\psi}=F\ket{\psi_0(\lambda_i)}+\sqrt{1-F^2}\,\ket{\eta},\qquad \braket{\psi_0(\lambda_i)|\eta}=0,
\label{eq:null}
\end{equation}
with $\ket\eta$ in the same symmetry sector as the ground state (singlet, same lattice-reflection characters). In the \emph{random} null model $\ket\eta$ is a random direction in that sector. In the \emph{local} null model $\ket\eta\propto(1-P_0)V\ket{\psi_0(\lambda_i)}$, with $P_0$ the projector on $\ket{\psi_0(\lambda_i)}$ and $V=\sum_{\langle i,j\rangle}r_{ij}\,\mathbf S_i\cdot\mathbf S_j$ a sum over all bonds with random weights $r_{ij}$, symmetrised over the lattice group. Both null pairs have the same fidelity, and hence the same $\|\Delta\rho\|_F$ and $\|\Delta\rho\|_1$, as the ground-state pair. A difference in $q_k$ between them and the ground-state pair is therefore a property of the direction in which the state changes, which the value of any unitarily invariant distance cannot detect. The local null pair is built from $V\ket{\psi_0}$ without the energy denominators $(E_0-E_n)^{-1}$ that enter the actual response of the ground state to a change of the Hamiltonian, so it is a qualitative model of local generation, not a perturbative calculation.

\begin{figure}[t]
    \centering
    \includegraphics[width=0.9\columnwidth]{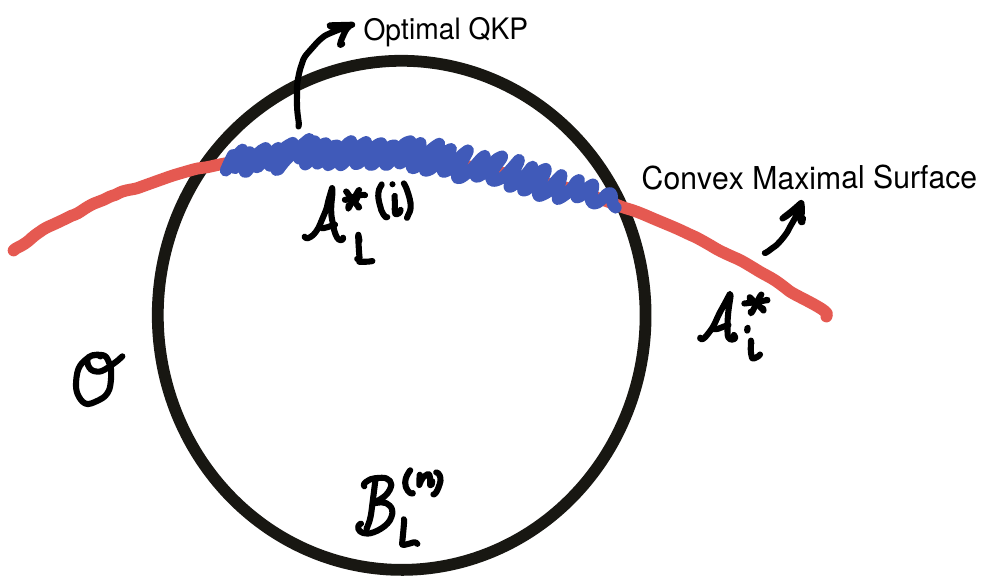}
    \caption{Schematic of the dual problem. The Lipschitz ball $\mathcal{B}_L$ is the set of observables with $\|A\|_L\le1$. The linear functional $A\mapsto\Tr[A\Delta\rho_i]$, whose level sets are hyperplanes normal to the Pauli vector $\Delta r^{(i)}$, is maximised where such a hyperplane supports the ball. If it touches a flat face (highlighted), every point of the face is a QKP with the same $\Wone$; this set is $\mathcal A^\ast_i$.}
    \label{fig:lip-ball}
\end{figure}

\subsection{What the pair of states fixes}
\label{sec:fixed}

The QKP belongs to a pair of states, and we assign it to the midpoint of the pair. It is in general not unique: if the supporting hyperplane touches a flat face of $\mathcal B_L$, the whole face $\mathcal A^\ast_i$ is optimal (Fig.~\ref{fig:lip-ball}). The distances $\Wone$, $\|\Delta\rho_i\|_F$, $\|\Delta\rho_i\|_1$ and the shares $d_k$ are fixed by the pair of states. The shares $w_k$, $q_k$ and all quantities built from the QKP refer to the element of $\mathcal A^\ast_i$ that the optimiser returns. We quantify their spread in Sec.~\ref{sec:robustness} and use them only where it is small compared with the effect being discussed.

\subsection{Operator types and plaquettes}
\label{sec:types}

\paragraph{Spin lattices.}
Strings are further classified by their flip content $f$, the number of $X$ or $Y$ factors. Strings with $f=0$ are diagonal in the $S^z$ basis (Ising-type); strings with $f=2$ are exchange-type, possibly dressed by $Z$ factors, and are resolved by whether the two flipped sites are horizontal or vertical nearest neighbours, diagonal neighbours, or farther apart; strings with $f\ge3$ are multi-spin-flip operators (Appendix~\ref{sec:appendix-A}). Since singlets are invariant under global $\pi$ rotations about $x$, $y$ and $z$, all odd-$k$ and odd-$f$ components vanish (Appendix~\ref{sec:appendix-C}).

\paragraph{Hubbard lattices.}
Each string is translated back to fermion operators with the Jordan--Wigner map and, after discarding spin and site labels, assigned to a class such as a density $n_i$, a double occupancy $D_i=n_{i\uparrow}n_{i\downarrow}$, a hop $c^\dagger_ic_j$, a density-dressed hop $n_ic^\dagger_jc_k$, or a pair hop. The classes are grouped into the sectors of Table~\ref{tab:sectors}.

\begin{table}[b]
\caption{Sectors of the Hubbard operator classes. $f$ is the number of fermion operators ($c$, $c^\dagger$) in the class; ``dressed'' means that at least one additional density factor $n_i$ or $D_i$ is present.}
\label{tab:sectors}
\begin{ruledtabular}
\begin{tabular}{lll}
Sector & $f$ & Example\\
\hline
density $n$ & 0 & $n_in_j$\\
double occupancy $D$ & 0 & $D_i n_j$\\
bilinear hop & 2 & $c^\dagger_ic_j$\\
dressed bilinear hop & 2 & $n_i c^\dagger_jc_k$\\
pair hop & $\ge4$ & $c^\dagger_{i\uparrow}c^\dagger_{i\downarrow}c_{j\downarrow}c_{j\uparrow}$\\
dressed pair hop & $\ge4$ & $D_i\,c^\dagger_jc^\dagger_kc_lc_m$\\
\end{tabular}
\end{ruledtabular}
\end{table}

\paragraph{Plaquette operators.}
To locate the QKP in space we use the four-flip sector ($k=f=4$) of the spin lattices. For an elementary plaquette $A$ we define
\begin{equation}
Q_A=\sum_{\bm\alpha\in\mathcal F_A}c_{\bm\alpha}\,G_{\bm\alpha},
\label{eq:QA}
\end{equation}
where $\mathcal F_A$ contains the eight strings $XXXX$, $XXYY$, $XYXY$, $XYYX$, $YXXY$, $YXYX$, $YYXX$ and $YYYY$ on the four sites of $A$. These are the four-spin-flip terms that also appear in plaquette ring exchange, which converts horizontal into vertical singlet pairs on a plaquette. The plaquette weight $w_4^{\mathrm{plaq}}$ is the part of $w_4$ carried by $\bigcup_A\mathcal F_A$. For two plaquettes we define the connected correlator
\begin{equation}
G_{AB}(\rho)=\tfrac12\Tr\!\left[\rho\{Q_A,Q_B\}\right]-\langle Q_A\rangle_\rho\langle Q_B\rangle_\rho ,
\label{eq:GAB}
\end{equation}
evaluated with the same $Q_A$, $Q_B$ in both states of the pair and averaged, $G^{(i)}_{AB}=\tfrac12[G_{AB}(\rho_i)+G_{AB}(\rho_{i+1})]$, and its normalised form $r_{AB}=G_{AB}/\sqrt{G_{AA}G_{BB}}$.

\subsection{Scope}
\label{sec:scope}

Four limits apply throughout. (i) Neither $\Wone$, nor $Q_A$, nor $G_{AB}$ is an entanglement measure: nonzero connected correlations occur in separable states, and statements about entanglement require an independent witness \cite{Horodecki09,GT09,Hauke16}. (ii) The lattices are small and open, so features along the sweeps are crossovers. Where Sec.~\ref{sec:how-much} relates one of them to the known transition of the frustrated ladder, this is an interpretation based on the correlations and the singlet gap, not a finite-size-scaling result. (iii) For the Hubbard model the site-erase maps of Eq.~\eqref{eq:Lipschitz} act on Jordan--Wigner qubits, so a hop between sites that are not adjacent in the qubit ordering is penalised on the intermediate sites, and the fermionic $\Wone$ depends on that ordering (Appendix~\ref{sec:appendix-A}); the fermionic locality $k$ used in our diagnostics does not. (iv) The null model of Sec.~\ref{sec:geometries} is evaluated on the $2\times4$ lattice and on the $2\times6$ ladder. On the $3\times4$ lattice we show that the $\Wone$ shares carry information beyond the operator-size distribution, but we do not test whether the two-body share of the ground-state change exceeds that of matched random changes.

\section{Numerical method}
\label{sec:method}

\begin{table*}[t]
\caption{Systems and sweeps. $N_q$ is the number of qubits of the dual space. Hubbard: $t=1$, $U$ from $0.5$ to $10$ in steps $\Delta U=0.5$ (19 adjacent pairs). Heisenberg: $\lambda=J_y/J_x$ on a logarithmic grid of 51 points from $0.02$ to $50$ (50 adjacent pairs per sweep), for $J_2=0$ and $J_2=0.5$. The last column gives the number of elementary plaquettes.}
\label{tab:runs}
\begin{ruledtabular}
\begin{tabular}{llcclc}
Model & Lattice & $N$ & $N_q$ & Operator classification & Plaquettes\\
\hline
Fermi--Hubbard & $2\times2$ & 4 & 8  & locality, fermionic classes & --\\
Fermi--Hubbard & $2\times3$ & 6 & 12 & locality, fermionic classes & --\\
Heisenberg & $2\times4$ & 8  & 8  & locality, spin-flip categories & 3\\
Heisenberg & $2\times6$ & 12 & 12 & locality, spin-flip categories & 5\\
Heisenberg & $3\times4$ & 12 & 12 & locality, spin-flip categories & 6\\
\end{tabular}
\end{ruledtabular}
\end{table*}

\paragraph{Ground states.}
Ground states of the systems in Table~\ref{tab:runs} are obtained by exact diagonalisation in the half-filled sector (Hubbard) and in the total-spin-singlet sector (Heisenberg; dimension $14$ for $N=8$ and $132$ for $N=12$). A point is retained only if the ground state is a nondegenerate singlet with a gap larger than $10^{-8}$ to the next level in the sector. No point failed this criterion. The $2\times8$ ladder (singlet-sector dimension $1430$) enters only through its singlet--singlet gap at $J_2=0.5$, obtained by exact diagonalisation on the same $\lambda$ grid. At every point we record the energy, the gap and, for the Heisenberg model, the bond correlators $\langle\mathbf S_i\cdot\mathbf S_j\rangle$ for each bond class.

\paragraph{Dual problem.}
Each pair is solved independently from a zero initial operator with the DMTL SDP \cite{DMTL21} in the consensus form of the alternating direction method of multipliers (ADMM) \cite{Boyd11}. Each iteration consists of a linear step that is diagonal in the Pauli basis, a projection that clips the spectrum of each site copy to $[-\tfrac12,\tfrac12]$, and a multiplier update (Appendix~\ref{sec:appendix-B}); the penalty parameter is $a=0.01$ and the over-relaxation parameter $1.6$. The final operator is rescaled to satisfy $\|A\|_L\le1$ exactly, so the reported $\Wone$ is a rigorous lower bound on the optimum. The global symmetries [$U(1)\times U(1)$ charge for Hubbard, SU(2) for Heisenberg] act as products of on-site unitaries, commute with the site-erase maps and preserve $\|A\|_L$; averaging an optimal $A$ over the group therefore yields a symmetric optimal $A$, and we store and diagonalise operators block by block in the corresponding symmetry sectors. We stopped when the relative changes of $\Wone$ and of the operator stayed below $2\times10^{-6}$ and $10^{-4}$ ($5\times10^{-4}$ for the $N=12$ Heisenberg lattices) over 50 iterations. Requiring convergence of the operator, and not only of $\Wone$, is necessary because $\Wone$ is constant on $\mathcal A^\ast_i$. All pairs converged within the cap of $6\times10^4$ iterations. Weights below $10^{-4}$, the operator tolerance, are treated as qualitative.

\paragraph{Null model and reference quantities.}
The shares $d_k$ are computed directly from $\Delta r_{\bm\alpha}$. The null pairs of Eq.~\eqref{eq:null} are constructed in the $S^z=0$ sector, projected on the singlet subspace and on the lattice-reflection characters of $\ket{\psi_0(\lambda_i)}$, and passed to the same $\Wone$ solver and Pauli analysis as the ground-state pairs. We evaluated them for the $2\times4$ Heisenberg lattice at four representative points ($J_2=0$ at $\lambda=0.04$, $0.14$ and $1.08$; $J_2=0.5$ at $\lambda=0.79$), with three independent realisations of each null type per point (twelve per type in total). Every realisation was generated from a recorded seed, so the draws are reproducible, and the reported ranges are taken over the realisations at each point. On the $2\times6$ ladder (singlet-sector dimension $132$) we used the same points and seeding, again with three realisations per type, and solved the pairs with the SU(2)-block ADMM solver.

\subsection{Independent verification and robustness}
\label{sec:robustness}

\paragraph{Independent solver.}
For the $2\times4$ Heisenberg lattice (18 pairs, both $J_2$) and the $2\times2$ Hubbard lattice (12 pairs) we solved the dual problem a second time with an independent implementation: an interior-point conic solver (Clarabel) applied to the same SDP, written directly in the charge-symmetry blocks with the global spin flip and lattice reflections imposed where $\Delta\rho_i$ is invariant under them (Appendix~\ref{sec:appendix-B}). The interior-point method returns both a feasible observable and a dual certificate, so $\Wone$ is bracketed from above and below. The two bounds agree to within $6\times10^{-8}$ for the ground-state pairs and $2\times10^{-7}$ for the reference distances used in the null and near-optimal comparisons. The values agree with those of the ADMM solver at every point checked, e.g., $\Wone=0.2728$ at the $J_2=0$ maximum and $0.9442$ at the $J_2=0.5$ maximum of the $2\times4$ lattice, and $0.1825$, $0.0683$ and $0.0264$ at $U=0.75$, $4.75$ and $9.75$ for $2\times2$ Hubbard. The shares $d_k$ were recomputed independently on all five lattices and agree as well. The $\Wone$ values of every sweep and the solver comparison are tabulated in the data files described in the Data availability statement.

\begin{figure*}[t]
\centering
\includegraphics[width=0.8\textwidth]{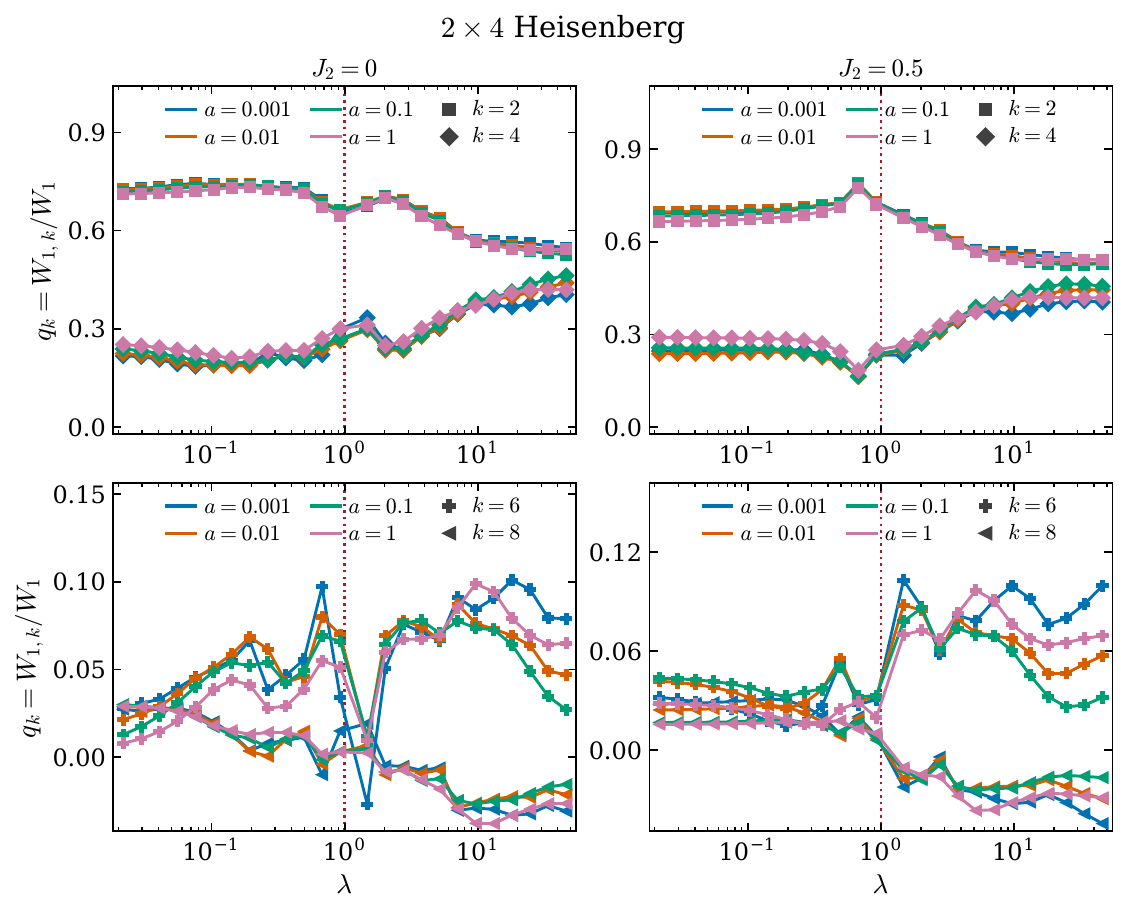}
\includegraphics[width=\textwidth]{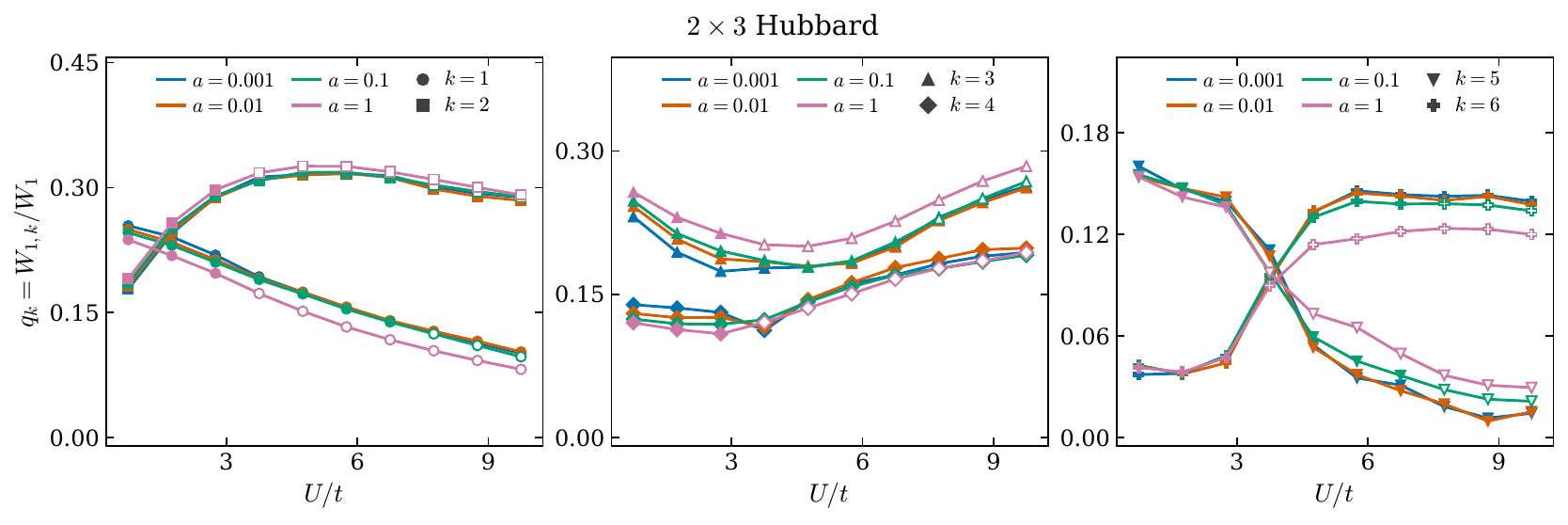}
\caption{Dependence of the locality shares $q_k$ on the ADMM penalty $a$, for the $2\times4$ Heisenberg lattice (top; $J_2=0$ left, $J_2=0.5$ right) and the $2\times3$ Hubbard lattice (bottom). The dependence of the plaquette weight is shown in Fig.~\ref{fig:admm-plaq}.}
\label{fig:robustness}
\end{figure*}

\paragraph{Nonuniqueness of the QKP.}
The two algorithms approach $\mathcal A^\ast_i$ differently: the interior-point method follows a central path towards the relative interior of the optimal face, whereas the point returned by ADMM depends on its penalty $a$ and on the starting point. At finite tolerance, Clarabel and ADMM returned observables with closely agreeing objective values; their locality shares $q_k$ differed by at most $0.020$ on the $2\times4$ Heisenberg lattice and $0.033$ on the $2\times2$ Hubbard lattice. Within ADMM, varying the penalty over $a=0.001$, $0.01$, $0.1$ and $1$ changed $q_k$ by at most $0.07$ on the $2\times4$ Heisenberg lattice, mostly in the small sectors $k=6$ and $8$, and by at most $0.04$ on the $2\times3$ Hubbard lattice (Fig.~\ref{fig:robustness}); the plaquette weight varied by $10$--$30\%$. These comparisons measure the sensitivity of the QKP-derived quantities across the runs performed; they do not bound their range over the whole optimal face, which would require minimising and maximising each share over the near-optimal feasible set. In what follows we interpret only differences and trends that exceed these spreads.

\paragraph{Numerical optimisation of the near-optimal two-body share.}
An optimal potential can be nonunique. To examine the sensitivity of its two-body share, we vary $A$ subject to $\|A\|_L\le1$ and $\mathrm{Tr}[A\,\Delta\rho]\ge(1-\epsilon)\Wone$, using each pair's reference distance $\Wone$. The two-body numerator $N_2(A)=\mathrm{Tr}[A\,\Pi_2\Delta\rho]$ is linear in $A$, where $\Pi_2$ projects onto two-site Pauli strings. Since $\Pi_2\Delta\rho$ has the symmetries of $\Delta\rho$, the symmetry reduction in Sec.~\ref{sec:method} also applies to this objective. We minimise $N_2$ for the ground-state pair and maximise it separately for each control at $\epsilon=10^{-6}$ and $10^{-3}$. We divide the returned numerators by the fixed reference distance of each pair. The reported margin is the resulting ground-state share minus the largest control share in its group. The primal--dual gap of the reference distance is at most $2\times10^{-7}$ for these pairs. For the share optimisations we report numerical objective values. Re-evaluating $N_2$ from the Pauli expansion of the returned observable gives agreement to $10^{-15}$.

\section{Results}
\label{sec:results}

\subsection{Ground-state response along the coupling sweeps}
\label{sec:how-much}

\begin{figure*}[tb]
\centering
\includegraphics[width=0.8\textwidth]{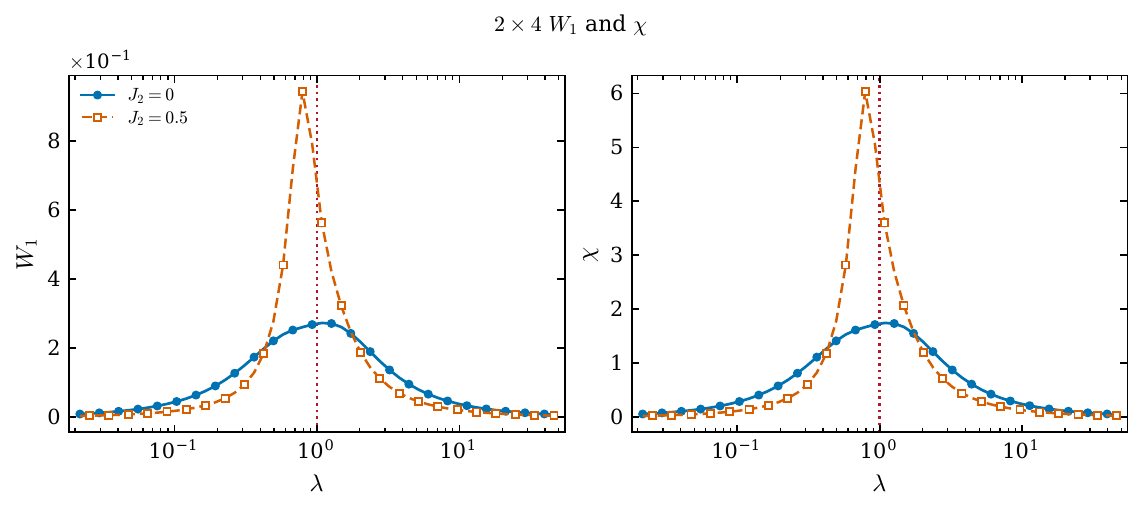}
\includegraphics[width=0.8\textwidth]{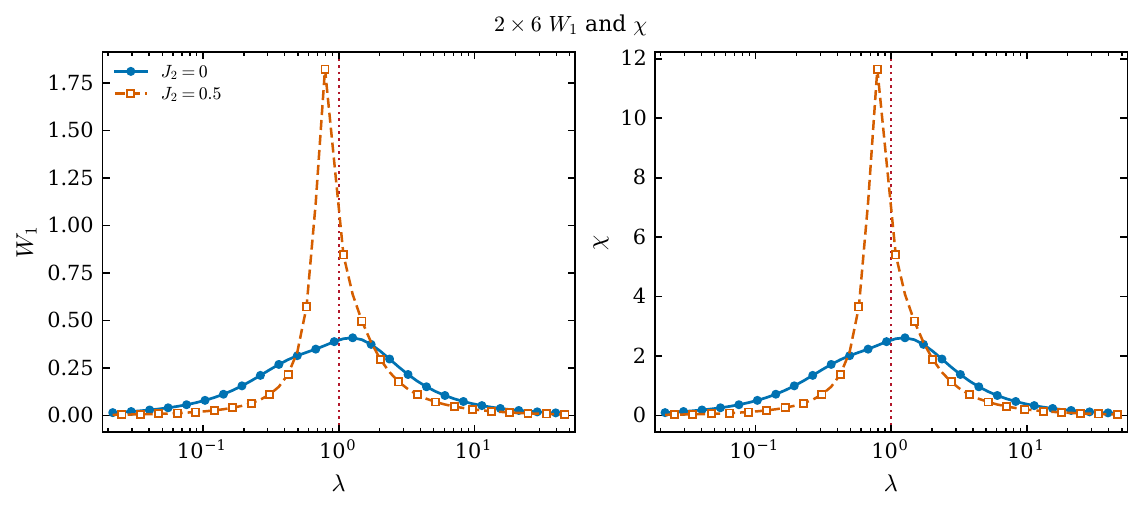}
\includegraphics[width=0.8\textwidth]{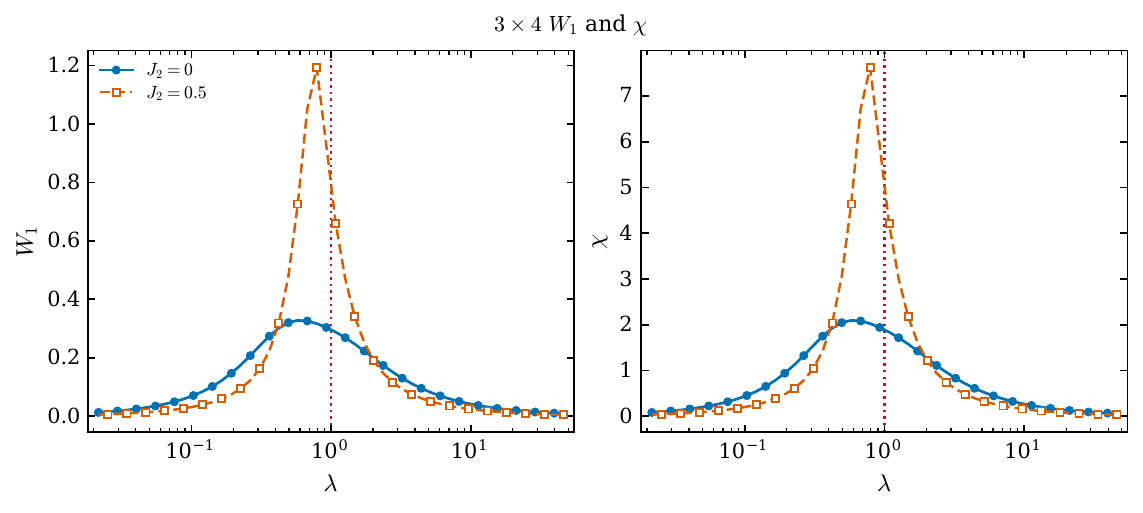}
\caption{Heisenberg lattices along $\lambda=J_y/J_x$: $\Wone$ between adjacent ground states (left) and $\chi=\Wone/\Delta\ln\lambda$ (right) for the $2\times4$ (top), $2\times6$ (middle) and $3\times4$ (bottom) lattices, $J_2=0$ (filled) and $J_2=0.5$ (open).}
\label{fig:how-much-heis}
\end{figure*}
\begin{figure*}[t]
\centering
\includegraphics[width=\textwidth]{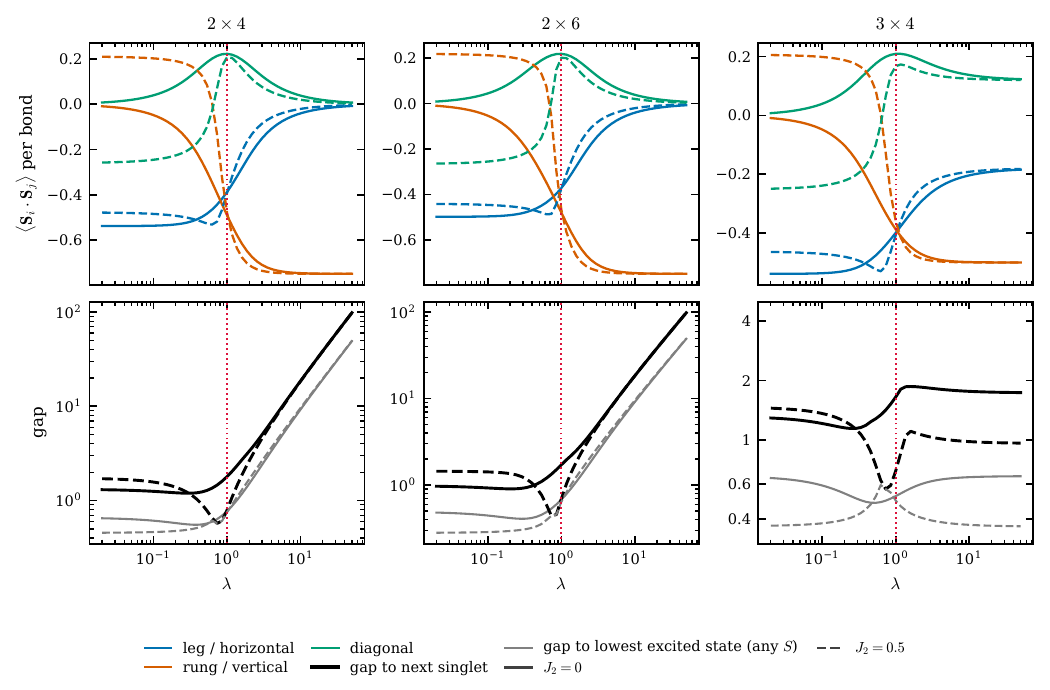}
\caption{Bond correlators and gaps along $\lambda=J_y/J_x$ for the $2\times4$, $2\times6$ and $3\times4$ Heisenberg lattices. Top: bond correlators $\langle\mathbf S_i\cdot\mathbf S_j\rangle$ averaged over each bond class (leg or horizontal, rung or vertical, diagonal). Bottom: gap from the ground state to the next singlet (black) and to the lowest excited state of any total spin (grey). Solid lines $J_2=0$, dashed $J_2=0.5$; the dotted line marks $\lambda=1$.}
\label{fig:bonds-gap}
\end{figure*}
\begin{figure*}[t]
    \centering
    \includegraphics[width=0.8\textwidth]{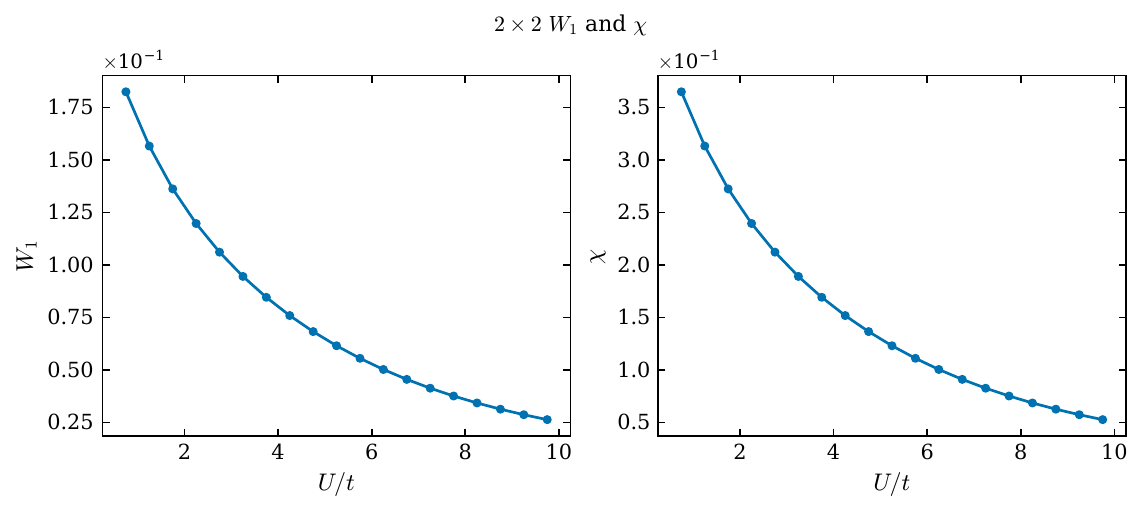}
    \includegraphics[width=0.8\textwidth]{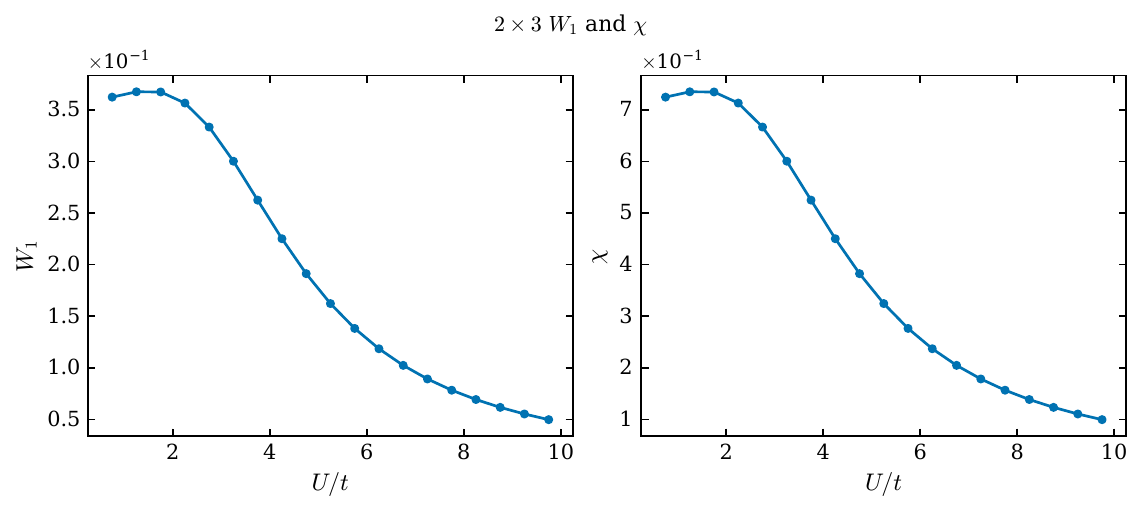}
    \caption{Hubbard lattices: $\Wone$ between adjacent ground states (left) and $\chi=\Wone/\Delta U$ (right) along the interaction sweep for the $2\times2$ and $2\times3$ lattices.}
    \label{fig:how-much-hub}
\end{figure*}

We first establish where along each sweep the ground state changes. Figure~\ref{fig:how-much-heis} shows $\Wone$ for the Heisenberg lattices, and Fig.~\ref{fig:bonds-gap} shows the corresponding bond correlators and gaps. For $J_2=0$ it has a single broad maximum, at $\lambda\approx1.1$--$1.3$ for the ladders and $\lambda\approx0.6$ for the $3\times4$ lattice, and decays towards both ends of the sweep. The small values at the ends mean that the ground state changes little per logarithmic step as it approaches the decoupled-chain and rung-singlet limits. The maximum lies where the dominant singlet correlations move from the legs to the rungs: the leg and rung correlators cross at $\lambda\approx0.8$ on the ladders and at $\lambda\approx1$ on the $3\times4$ lattice (Fig.~\ref{fig:bonds-gap}, top). The singlet gap (Fig.~\ref{fig:bonds-gap}, bottom) varies smoothly through this region, and for the ladders the crossover is smooth because the two-leg ladder is gapped for all rung couplings \cite{DR96}. The profiles are not symmetric under $\lambda\to1/\lambda$, which is a symmetry only of square lattices.

Frustration changes the picture qualitatively. For $J_2=0.5$ the maximum of $\Wone$ becomes sharp and moves to $\lambda\approx0.8$ on all three lattices, where its height grows by a factor of $3.5$--$4.5$. At the same point the rung correlator changes sign abruptly (Fig.~\ref{fig:bonds-gap}), from $+0.21$ (ferromagnetic rungs) at small $\lambda$ to $-0.75$ (rung singlets) on the ladders, and the singlet--singlet gap dips sharply. On the $\lambda$ grid its minimum is $0.57$ on the $2\times4$ ladder (from $1.70$ at $\lambda=0.02$) and $0.44$ on the $2\times6$ ladder (from $1.45$), both at $\lambda=0.73$, and additionally, $0.36$ on the $2\times8$ ladder (from $1.16$) at $\lambda=0.86$; near the dip the lowest excitation is a singlet. The maximum of $\Wone$, plotted at the midpoint $\lambda=0.79$, belongs to the interval between these two grid nodes, so the $\Wone$ maximum and the gap dip occur in the same window. The minimum decreases with ladder length, but three sizes on this grid do not determine how the gap closes, in particular whether the transition is continuous or first order with an avoided crossing \cite{KLS08,HS10}. With couplings on both diagonals of every plaquette, the $2\times C$ lattice is the frustrated (cross-coupled) two-leg ladder, which has a Haldane-type phase with ferromagnetic rung correlations at small rung coupling and a rung-singlet phase at large rung coupling, separated by a quantum phase transition \cite{HS10,KLS08}. The sharp maximum of $\Wone$ on the ladders is consistent with a finite-size signature of this transition. The $3\times4$ lattice is not a ladder, and this phase assignment does not apply to it; it shows the same sign change of the vertical correlations and a singlet-gap minimum of $0.57$ at $\lambda=0.73$.

For the Hubbard model (Fig.~\ref{fig:how-much-hub}), $\Wone$ on the $2\times2$ lattice decreases monotonically from about $0.18$ at $U\approx0.75$ to about $0.03$ at $U\approx9.75$. On the $2\times3$ lattice it rises to a maximum of about $0.37$ near $U\approx1.5$ and then decreases, most steeply at $U\approx3$--$5$, to about $0.05$. The decrease reflects the approach to the strong-coupling regime, in which the ground state converges to the singlet of the effective Heisenberg model and changes only through corrections in $t/U$.

\subsection{Locality shares and the equal-fidelity test}
\label{sec:how-many}

\begin{figure*}[t]
    \centering
    \includegraphics[width=0.8\textwidth]{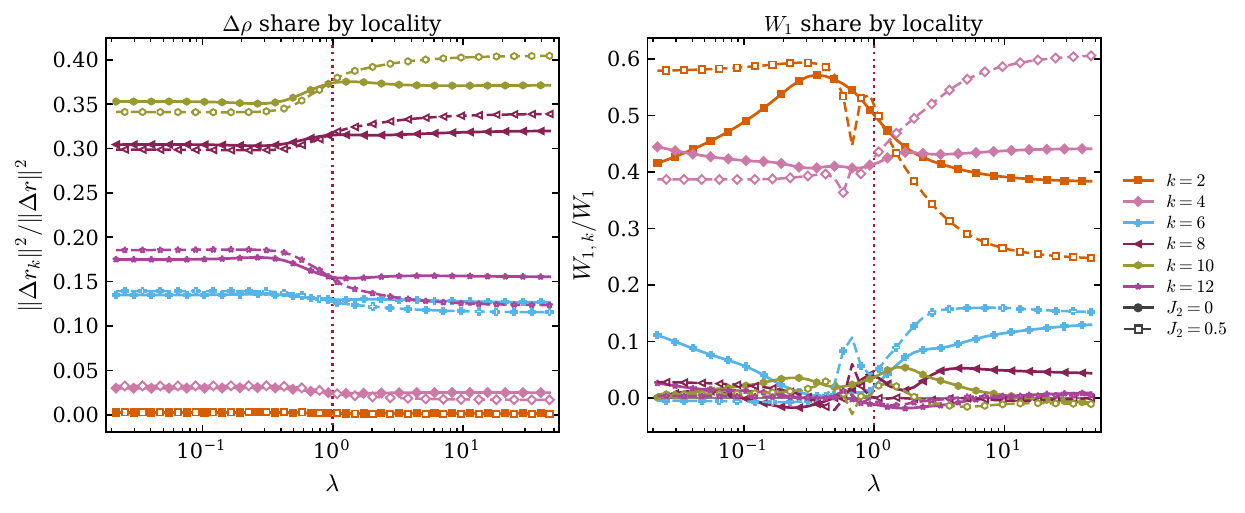}
    \includegraphics[width=0.8\textwidth]{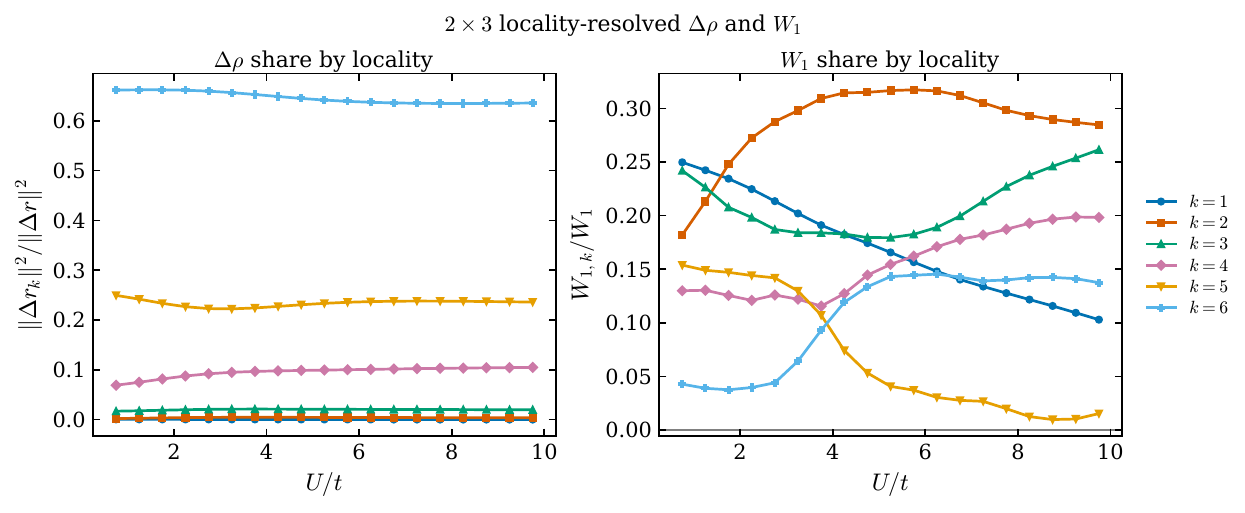}
    \caption{Locality-resolved distances for the $3\times4$ Heisenberg lattice (top; $J_2=0$ filled, $J_2=0.5$ open) and the $2\times3$ Hubbard lattice (bottom). Left: operator-size distribution $d_k$ of the state change [Eq.~\eqref{eq:dk}], which is also the locality decomposition of the Hilbert--Schmidt distance and the trace distance with its canonical optimal observable. Right: $\Wone$ shares $q_k$ [Eq.~\eqref{eq:qk}]. The other lattices are shown in Appendix~\ref{sec:appendix-E}.}
    \label{fig:how-many}
\end{figure*}
\begin{figure*}[t]
    \centering
    \includegraphics[width=\textwidth]{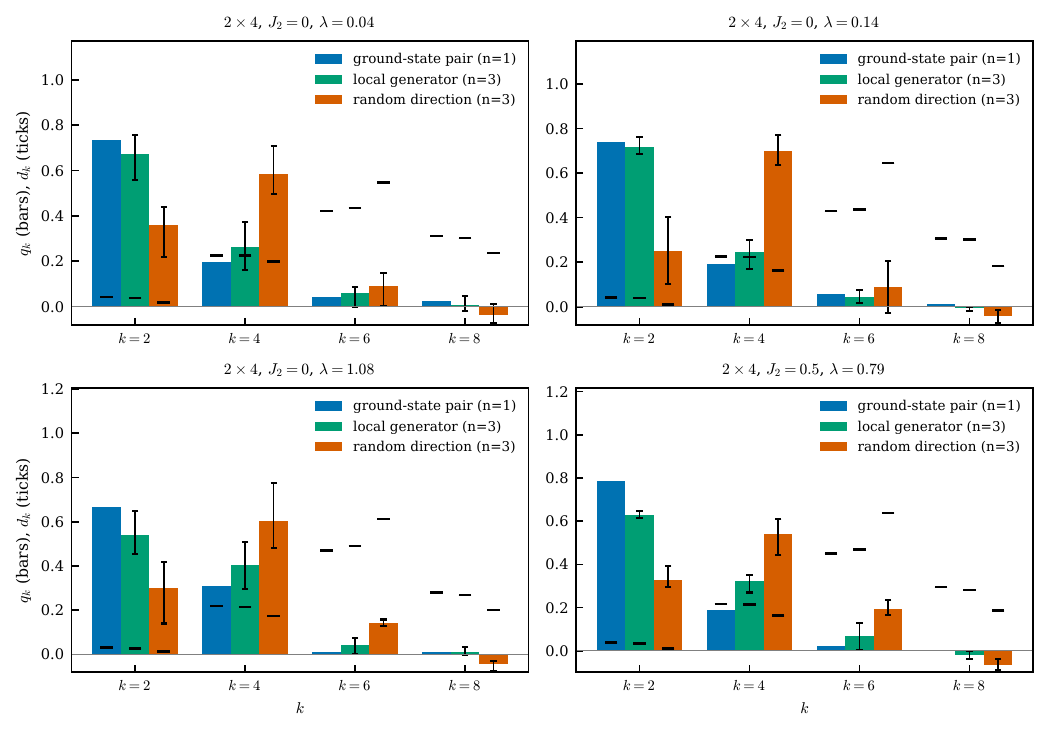}
    \caption{Null model, $2\times4$ Heisenberg lattice. Bars: $\Wone$ shares $q_k$ for the ground-state pair (blue), a partner state generated by a random local bond operator (green) and a random partner in the same symmetry sector (orange), all at the same fidelity [Eq.~\eqref{eq:null}]. Bars give the mean and whiskers the range over independent realisations of each null type (three per point). Black ticks: $d_k$ of each pair, which is concentrated on many-body operators in all cases.}
    \label{fig:null}
\end{figure*}

Figure~\ref{fig:how-many} decomposes the distance between neighbouring ground states by locality. The two distributions are nearly inverted on every lattice. In the $3\times4$ Heisenberg lattice, the sectors $k=8$ and $10$ carry $63.9$--$74.3\%$ of $\|\Delta\rho\|_F^2$ and $k=12$ a further $12.4$--$18.6\%$, while $k=2$ and $4$ together carry less than $4\%$. In the $\Wone$ geometry, $k=2$ and $4$ carry $82.5$--$98.7\%$ of the distance along the whole sweep. The other lattices follow the same pattern (Appendix~\ref{sec:appendix-E}). In the $2\times6$ lattice, $k=2$ and $4$ carry less than $4\%$ of $\|\Delta\rho\|_F^2$ and essentially all of $\Wone$ (the higher sectors largely cancel); in the $2\times3$ Hubbard lattice, $k\le3$ carries less than $3\%$ of $\|\Delta\rho\|_F^2$ and $64.9$--$69.5\%$ of $\Wone$.

The Lipschitz budget of Eq.~\eqref{eq:Lip-budget} indicates why few-body strings can carry a large part of $\Wone$, but not how large that part is. The matched comparison in Fig.~\ref{fig:null} (values in Table~\ref{tab:null}) tests whether a large low-body share alone distinguishes a ground-state change. At $J_2=0$ and $\lambda=0.14$, the ground-state pair gives $q_2+q_4=0.930$, which lies inside the range $0.870$--$1.042$ of its three random controls. Resolving the two-body sector separates them: $q_2=0.740$ for the ground-state pair and $0.101$--$0.405$ for the controls. At each of the four points the ground-state $q_2$ exceeds the largest random value sampled there. The margins are $29.6$, $33.6$ and $24.9$ percentage points at $\lambda=0.04$, $0.14$ and $1.08$ for $J_2=0$, and $39.0$ points at $\lambda=0.79$ for $J_2=0.5$. All three constructions give $d_2\le4.8\%$.

The local-bond draws give $q_2$ between $0.45$ and $0.76$, compared with $0.10$--$0.44$ for the random draws and $0.67$--$0.78$ for the ground-state pairs. For the local-bond construction the separation is not uniform: the largest local-bond value ($0.755$ and $0.762$) exceeds the ground-state value ($0.736$ and $0.740$) by $1.9$ and $2.2$ percentage points at $\lambda=0.04$ and $0.14$ for $J_2=0$, whereas the ground-state value is the larger by $1.8$ points at $\lambda=1.08$ and by $13.5$ points at $\lambda=0.79$ ($J_2=0.5$). The mean distance over the local draws also exceeds the random-draw mean at each sampled point, and the individual distances overlap only at $\lambda=1.08$. The two comparisons probe different quantities: $\Wone$ measures the total response and $q_2$ resolves its composition. The local-bond construction omits the excitation-energy denominators of ground-state perturbation theory and serves as a qualitative comparison.

Table~\ref{tab:nearopt} gives the numerical results at the frustrated point ($J_2=0.5$, $\lambda=0.79$, $F=0.963$). At $\epsilon=10^{-6}$ and $10^{-3}$, minimisation for the ground-state pair returned two-body shares of $0.733$ and $0.597$, respectively. The largest values found by maximising over the three random-direction controls were $0.399$ and $0.473$, giving positive margins of $33.4$ and $12.4$ percentage points. For the local-bond controls the corresponding values were $0.694$ and $0.794$, giving margins of $+3.9$ and $-19.6$ points. Thus the ordering of the computed shares for the local-bond comparison changed at the looser tolerance. We performed this numerical test at the frustrated point only. In the seeded draws, the smallest random-direction margin for the original returned observables occurred at $\lambda=1.08$, $J_2=0$ ($24.9$ points).

\begin{table*}[t]
\caption{Numerical two-body shares at $J_2=0.5$, $\lambda=0.79$ on the $2\times4$ ladder ($F=0.963$). The third column uses the observable returned by the original distance calculation. The last two columns give shares found by minimising the ground-state numerator or maximising each control numerator subject to $\mathrm{Tr}[A\Delta\rho]\ge(1-\epsilon)\Wone$ and the Lipschitz constraint. Each share is normalised by its pair's fixed reference distance. Margins are computed before rounding and reported in percentage points (pp).}
\label{tab:nearopt}
\begin{ruledtabular}
\begin{tabular}{lcccc}
pair & $\Wone$ & returned & $\epsilon=10^{-6}$ & $\epsilon=10^{-3}$ \\
\hline
ground state (min.) & 0.9442 & 0.784 & 0.733 & 0.597 \\
random direction 1 (max.) & 0.7539 & 0.300 & 0.324 & 0.394 \\
random direction 2 (max.) & 0.8181 & 0.394 & 0.399 & 0.473 \\
random direction 3 (max.) & 0.7906 & 0.296 & 0.308 & 0.377 \\
local bond 1 (max.) & 0.8580 & 0.619 & 0.657 & 0.788 \\
local bond 2 (max.) & 0.9011 & 0.614 & 0.644 & 0.747 \\
local bond 3 (max.) & 0.9168 & 0.649 & 0.694 & 0.794 \\
\hline
margin, random (pp) & & 39.0 & 33.4 & 12.4 \\
margin, local bond (pp) & & 13.5 & 3.9 & $-19.6$ \\
\end{tabular}
\end{ruledtabular}
\end{table*}

\begin{figure*}[t]
\centering
\includegraphics[width=\textwidth]{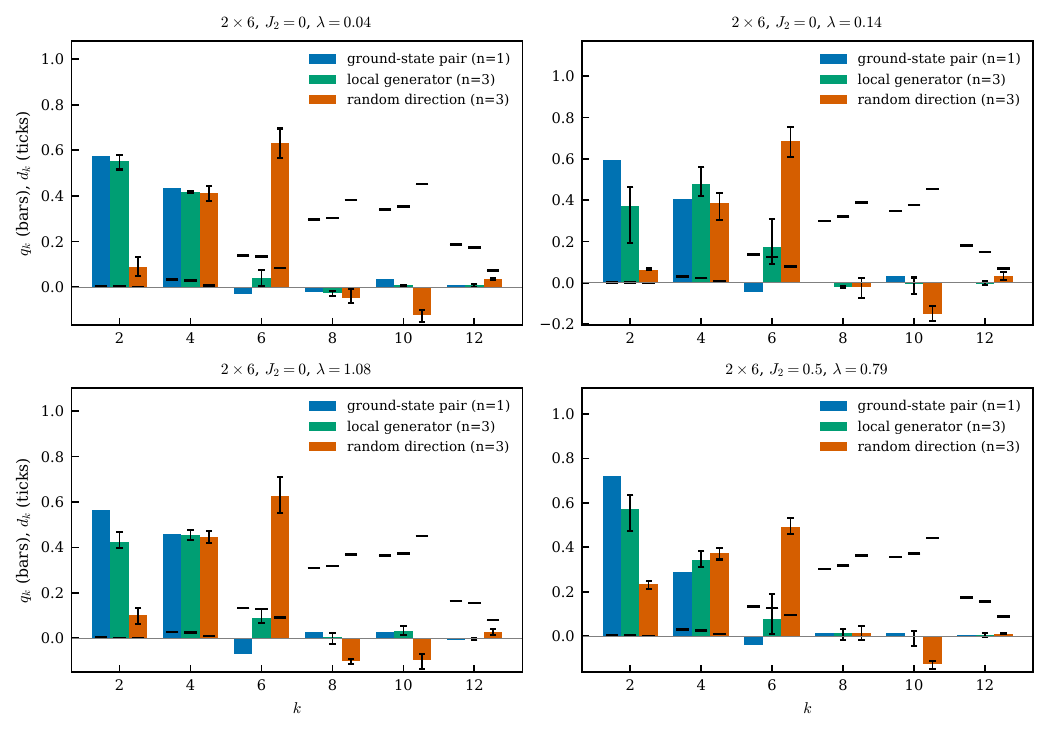}
\caption{Null model, $2\times6$ Heisenberg lattice, in the format of Fig.~\ref{fig:null}. Three realisations per null type at each point.}
\label{fig:null2x6}
\end{figure*}

We repeated the comparison on the $2\times6$ ladder at the same four points (Fig.~\ref{fig:null2x6}, Table~\ref{tab:null2x6}). The ground-state $q_2$ ($0.56$--$0.72$) exceeds the largest random-direction value ($0.05$--$0.25$ over all draws) at every point, by $44.4$, $52.7$, $43.2$ and $47.3$ percentage points. Here $q_2+q_4$ also separates the two ($1.00$--$1.02$ against at most $0.64$), because the random draws place weight in the six-body sector. The local-bond draws ($q_2=0.19$--$0.63$) lie below the ground-state value by $13.4$, $9.6$ and $8.5$ points at $\lambda=0.14$, $1.08$ and $0.79$ and above it by $0.3$ points at $\lambda=0.04$. All pairs have $d_2\le0.31\%$. Near-optimal share optimisations and an independent interior-point check are beyond the reach of our interior-point solver for $N=12$.

\subsection{Redistribution across locality sectors}
\label{sec:how-changes}

Along the sweeps, $d_k$ is nearly featureless: in the $3\times4$ Heisenberg lattice its shares change by at most $3.6$ percentage points for $0.5<\lambda<2$, and in the $2\times3$ Hubbard lattice they are almost constant in $U$ (Fig.~\ref{fig:how-many}, left). The $\Wone$ shares $q_k$, by contrast, reorganise at the crossovers identified in Sec.~\ref{sec:how-much}, by amounts well above the optimiser spread of Sec.~\ref{sec:robustness}.

\paragraph{Unfrustrated Heisenberg lattices.}
On the ladders at $J_2=0$, weight moves from two-body to four-body operators towards the rung-singlet regime. In the $2\times4$ ladder the two-body share decreases from about $0.74$ to $0.54$ and the four-body share grows from $0.2$ to $0.44$; in the $2\times6$ ladder the four-body share grows from $0.39$ to $0.59$ and overtakes the two-body share at $\lambda\approx4$. In the $3\times4$ lattice the two-body share first rises to $0.57$ near $\lambda\approx0.4$ and then falls to $0.38$, while the four-body share stays near $0.42$ and the weight goes instead to six-body operators ($0.13$ at large $\lambda$). At large $\lambda$ the six- and eight-body sectors contribute with opposite signs; in the $2\times6$ ladder the eight-body share reaches $-0.12$ for $J_2=0$ and $-0.14$ for $J_2=0.5$.

\paragraph{Frustrated Heisenberg lattices.}
At $J_2=0.5$ the reorganisation is concentrated in the narrow window of the $\Wone$ maximum, where its character depends on the lattice. On the ladders the two-body share rises transiently, from $0.70$ to $0.79$ on $2\times4$ and from $0.53$ to $0.72$ on $2\times6$, while the four-body share dips from $0.41$ to $0.29$ on $2\times6$; beyond the maximum the four-body share grows to $0.44$ ($2\times4$) and $0.6$ ($2\times6$). On the $3\times4$ lattice the two-body share dips from $0.59$ to $0.45$ in the window $\lambda\approx0.6$--$0.7$, while the six- and eight-body shares spike, and beyond the maximum the four-body share rises to $0.6$ and dominates. In all cases the change of the ground state across the frustration-induced transition is carried by a different set of operators than on either side of it, and $d_k$ shows none of this.

\paragraph{Hubbard lattices.}
In the $2\times3$ lattice $q_k$ reorganises between $U\approx2$ and $U\approx6$: the five-site share falls from $0.15$ to below $0.04$, the six- and four-site shares rise, and the two-site share rises to a maximum of $0.317$ near $U\approx5.75$ and then decreases slowly to $0.285$ at $U=9.75$. This is the interval in which $\Wone$ decreases most steeply (Fig.~\ref{fig:how-much-hub}). The weak- and strong-coupling regimes therefore differ not only in how much the ground state changes per step, but in which localities carry the change.

\subsection{Exchange and charge contributions}
\label{sec:which-kind}

\begin{figure*}[t]
\centering
\includegraphics[width=\textwidth]{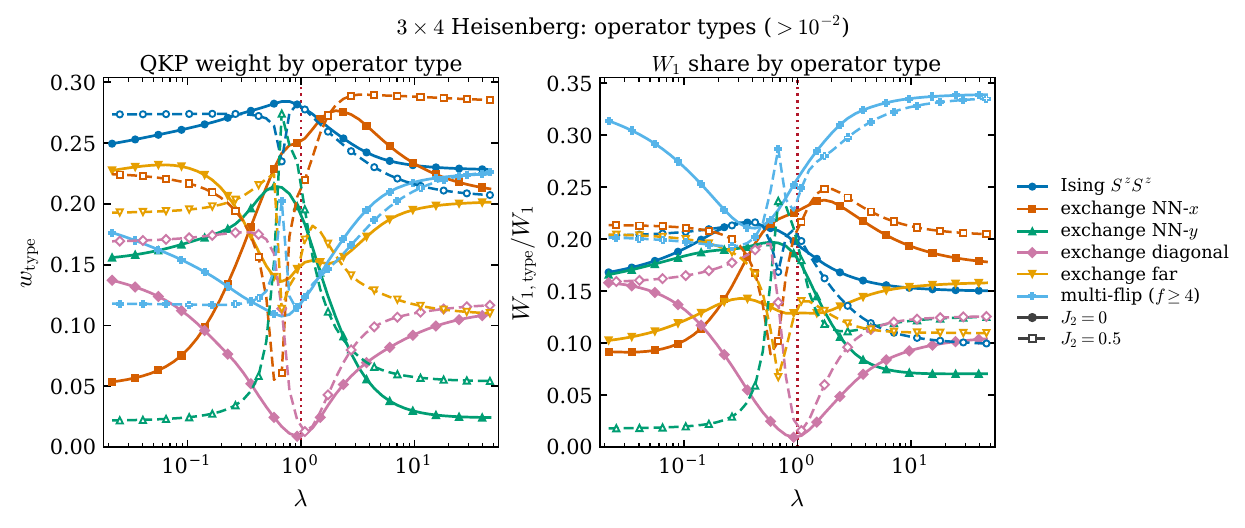}
\includegraphics[width=\textwidth]{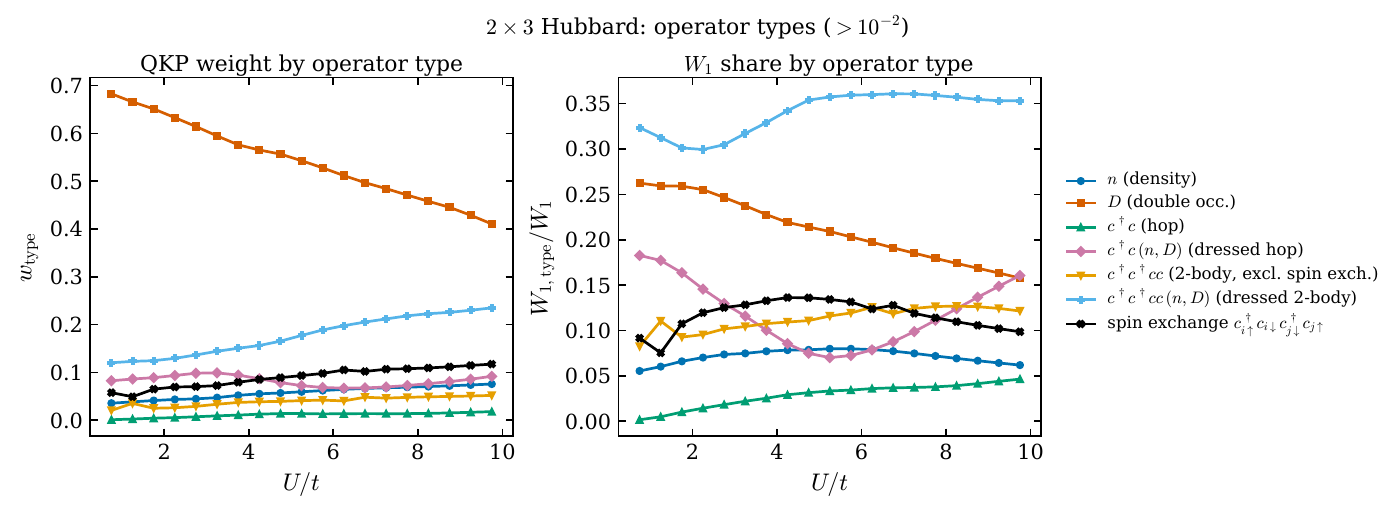}
\caption{Operator types that carry the QKP (left, $w$) and $\Wone$ (right, share of $\Wone$), for the $3\times4$ Heisenberg lattice (top; $J_2=0$ filled, $J_2=0.5$ open) and the $2\times3$ Hubbard lattice (bottom). Only types with weight above $10^{-2}$ are shown; the full resolution is given in Appendix~\ref{sec:appendix-D}.}
\label{fig:which-kind}
\end{figure*}

\paragraph{Heisenberg lattices.}
Resolving the shares by operator type (Fig.~\ref{fig:which-kind}, top) identifies the operators through which the reorganisation proceeds. On the $3\times4$ lattice at $J_2=0$, the rung (NN-$y$) exchange share is $0.17$ at $\lambda\approx0.02$ and peaks at $0.20$ near $\lambda\approx0.6$. It subsequently falls to $0.07$, while leg (NN-$x$) exchange rises from $0.09$ to $0.24$ near $\lambda\approx2$. This follows the term of the Hamiltonian that drives the change. At small $\lambda$ the change of the Hamiltonian is $\delta\lambda$ times the rung term; at large $\lambda$, $H/\lambda$ is the rung term plus $\lambda^{-1}$ times the leg term, so on the ladders, where the rungs are then nearly frozen into singlets, the change is driven by the leg term. The ground-state response also involves the energy denominators of all excited states, so this argument identifies the driving term but does not by itself predict the shares. Four-flip operators carry $0.21$--$0.30$ of $\Wone$, most at large $\lambda$. Exchange on diagonal pairs carries about $0.16$ of $\Wone$ at small $\lambda$ and collapses to about $0.01$ near $\lambda\approx1$ for both $J_2$; with frustration it stays near $0.18$ up to the $\Wone$ maximum before collapsing, while the rung-exchange share spikes to $0.23$ at the maximum.

\paragraph{Hubbard lattices.}
In the $2\times3$ Hubbard lattice (Fig.~\ref{fig:which-kind}, bottom), double occupancy carries the largest part of the QKP norm (from $0.68$ to $0.41$ along the sweep), while the largest share of $\Wone$ is carried by density-dressed two-body terms ($0.30$--$0.36$), followed by double occupancy, whose share decreases from $0.26$ to $0.16$. Bare hops carry at most $0.05$. One might expect the two-site content to approach that of the Heisenberg model at large $U$, \ie, to be carried increasingly by the spin-exchange class $c^\dagger_{i\uparrow}c_{i\downarrow}c^\dagger_{j\downarrow}c_{j\uparrow}$. Its weight in the QKP does grow, from about $0.06$ at $U=1$ to $0.12$ at $U=10$, but its share of $\Wone$ is nonmonotonic, peaking at $0.14$ near $U\approx4.5$ and falling to $0.10$ at $U=10$, and its fraction of the two-site sector ranges from $0.35$ to $0.50$. For the Jordan--Wigner ordering used here and $U\le10$, the change of the Hubbard ground state is therefore carried mainly by charge (density and double-occupancy) operators rather than by spin exchange; these data do not determine at which $U$, if any, spin exchange would take over.

\subsection{Spatial structure of the four-spin response}
\label{sec:where}

\begin{figure*}[tb]
\centering
\includegraphics[width=\textwidth]{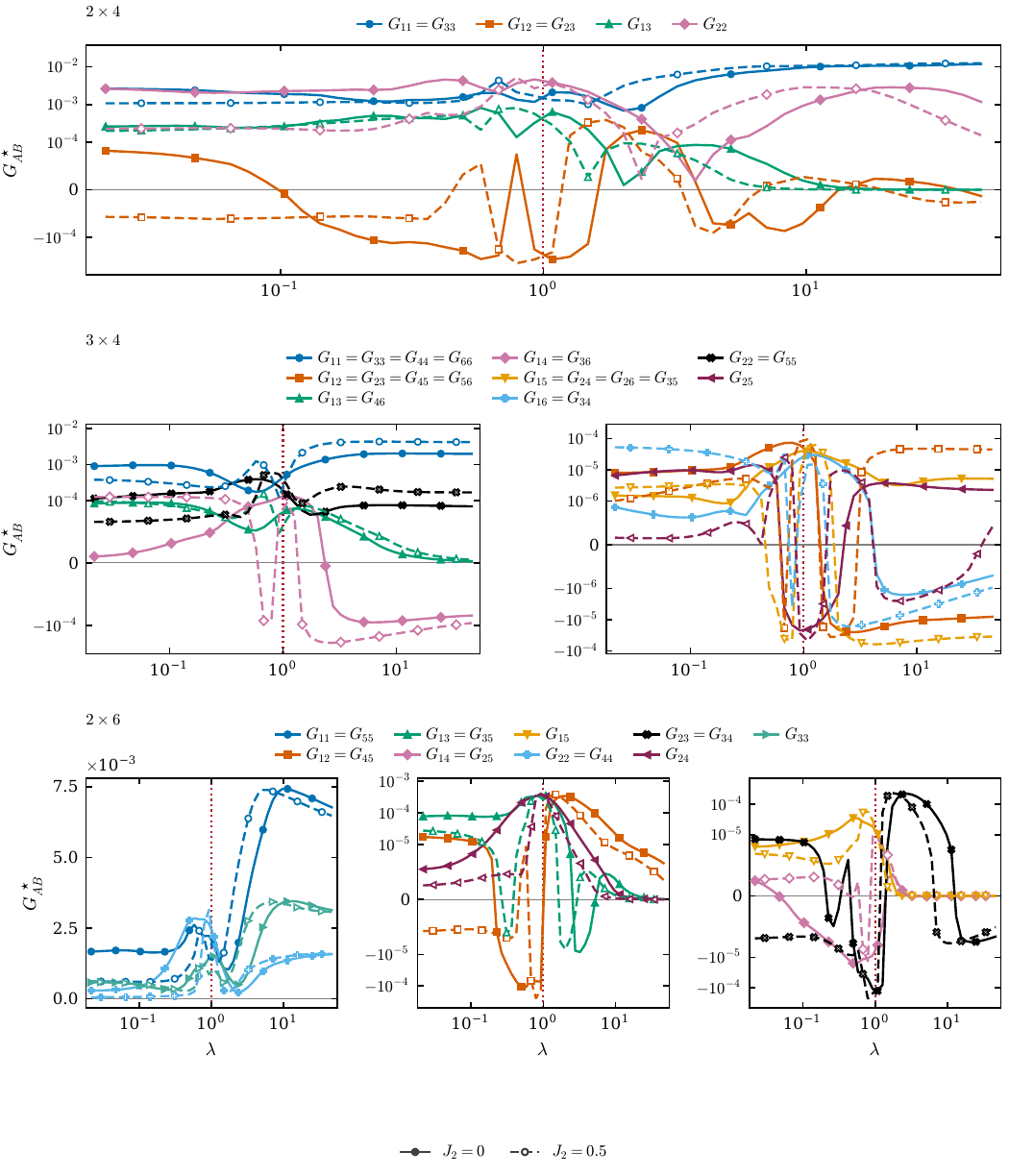}
\caption{Plaquette correlations $G^\star_{AB}$ versus $\lambda$ for the $2\times4$ (top), $3\times4$ (middle) and $2\times6$ (bottom) Heisenberg lattices, $J_2=0$ (filled) and $J_2=0.5$ (open). Plaquettes are numbered row by row. Each lattice has one legend above its panels; curves are split over panels by magnitude, and mirror-symmetric pairs are drawn once and share a label when they agree within $5\times10^{-3}$ of the maximum $|G|$ over both sweeps.}
\label{fig:where}
\end{figure*}

\splitbegin{fig:rAB}
\begin{figure}[tb]
\centering
\includegraphics[width=\columnwidth]{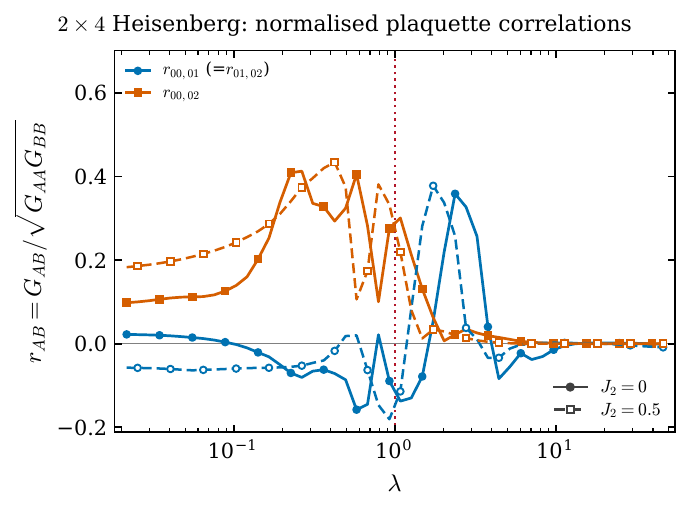}
\scaption{Normalised plaquette correlations $r_{AB}=G_{AB}/\sqrt{G_{AA}G_{BB}}$ for the $2\times4$ Heisenberg lattice: neighbouring plaquettes (blue) and end plaquettes (orange); $J_2=0$ (filled), $J_2=0.5$ (open).}
\end{figure}
\begin{figure}[tb]
\centering
\includegraphics[width=\columnwidth]{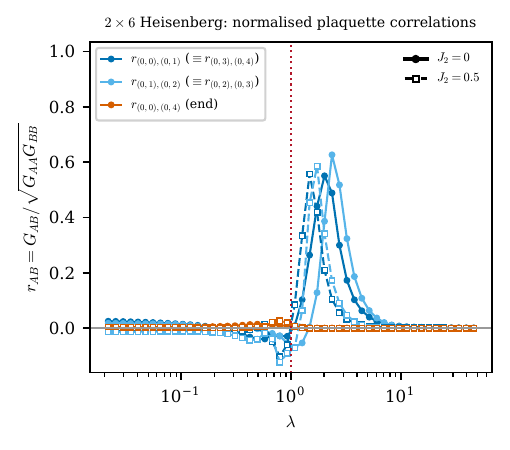}
\scaption{As Fig.~\ref{fig:rAB}a, for the $2\times6$ Heisenberg lattice: neighbouring plaquettes (blue; the two classes not related by reflection) and end plaquettes (orange).}
\end{figure}
\begin{figure}[tb]
\centering
\includegraphics[width=\columnwidth]{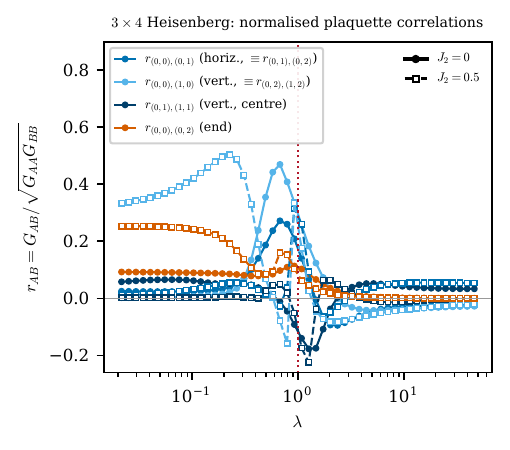}
\scaption{As Fig.~\ref{fig:rAB}a, for the $3\times4$ Heisenberg lattice: horizontal neighbours, vertical neighbours at the edge and in the centre, plaquettes two apart in a row, and diagonal neighbours, each with its own colour and marker.}
\end{figure}
\splitend

The four-body sector carries $6.7$--$24.8\%$ of the QKP norm and up to $60.6\%$ of $\Wone$ at large $\lambda$. We ask whether the weight of its four-spin-flip part is spread over all such strings or concentrated on particular spatial structures.

\paragraph{Plaquettes are strongly favoured.}
Plaquette strings, which flip all four spins of an elementary plaquette, make up $4.3\%$ of the four-flip strings in the $2\times4$ lattice, $1.0\%$ in $2\times6$ and $1.2\%$ in $3\times4$. They carry $15.3$--$44.5\%$, $12.7$--$37.9\%$ and $5.5$--$26.3\%$ of the four-flip weight, respectively, an enrichment by a factor of $3.6$ to $37.5$ over their share of strings, for both $J_2=0$ and $J_2=0.5$ (Fig.~\ref{fig:gab-extra}). The absolute plaquette weight, $0.52$--$2.35\%$ of the QKP norm in the $2\times6$ lattice, is similar to that of the $2\times4$ lattice, so the plaquette strings are not diluted as the lattice grows. The plaquette share generally grows with $\lambda$. On the ladders this is the rung-singlet regime, where resonances between horizontal and vertical singlet pairs on a plaquette are a natural four-spin process; on the $3\times4$ lattice the large-$\lambda$ limit is instead a product of spin-$\tfrac12$ doublets on the three-site columns. Whether the plaquette coefficients reproduce a cyclic ring-exchange operator could be tested by projecting the QKP onto that operator, which we have not done. In the $3\times4$ lattice the plaquette share is smallest ($6.1$--$13.6\%$ at $J_2=0$) because other four-flip strings carry about twice as much weight as in the ladders. Frustration raises the plaquette share to $26.3\%$ at large $\lambda$.

\paragraph{Plaquette correlations.}
The connected correlations of the plaquette operators (Fig.~\ref{fig:where}) decrease with distance. In the $2\times6$ ladder all off-diagonal correlations are below $5\times10^{-4}$; they are largest at distance $2$, about $4\times10^{-4}$ near $\lambda\approx0.8$--$0.9$, and an order of magnitude smaller at distances $3$ and $4$. In the $3\times4$ lattice the vertical correlation exceeds the horizontal one at $J_2=0$ (maxima $1.3\times10^{-4}$ and $7.4\times10^{-5}$), consistent with $\lambda$ scaling only the vertical bonds, and frustration changes both the magnitude and the sign of the correlations at large $\lambda$. Normalised by the plaquette variances (Fig.~\ref{fig:rAB}a), the correlations of the $2\times4$ ladder are appreciable only in the crossover region: the end plaquettes reach $r_{AB}\approx0.4$ at $\lambda\approx0.2$--$0.6$, and neighbouring plaquettes reach $r_{AB}\approx0.36$--$0.38$ at $\lambda\approx2$--$2.5$; for $\lambda\gtrsim4$, where the ground state is close to a product of rung singlets, $r_{AB}$ vanishes. The $2\times6$ ladder (Fig.~\ref{fig:rAB}b) shows the same structure: neighbouring plaquettes reach $r_{AB}\approx0.55$--$0.63$ at $\lambda\approx1.5$--$2.4$ for both $J_2$, while the correlation between the end plaquettes, which are four plaquettes apart, stays below $0.03$. On the $3\times4$ lattice (Fig.~\ref{fig:rAB}c), the vertical neighbours at the edge reach $r_{AB}=0.47$ at $\lambda\approx0.7$ for $J_2=0$ and $0.50$ at $\lambda\approx0.2$ for $J_2=0.5$, and the horizontal neighbours $0.27$ and $0.32$. The vertical neighbours in the centre are positive but below $0.07$ at small and large $\lambda$, and anticorrelated in the crossover region, reaching $r_{AB}=-0.18$ ($J_2=0$) and $-0.22$ ($J_2=0.5$) at $\lambda\approx1.3$. Plaquettes two apart in a row reach $0.25$ for $J_2=0.5$ at small $\lambda$, and diagonal neighbours stay below $0.17$. The sign of the nearest-neighbour correlations changes along the sweeps and is not a robust feature. The normalising variances are given in Appendix~\ref{sec:appendix-C}; where they are smallest, of order $10^{-4}$, the normalised values are least reliable, and we have not tested the signs of $r_{AB}$ across solver settings.

\section{Discussion}
\label{sec:discussion}

The equal-fidelity test isolates a feature of the operator composition that a total distance cannot specify. At fixed overlap and within the same symmetry sector, the sampled changes put different fractions of their distinguishability into two-body observables. On the $2\times4$ ladder, combining the two- and four-body sectors conceals this difference; on $2\times6$ the random controls also move weight into the six-body sector, so the combined share separates as well. This is why the locality resolution remains useful even when a few sectors account for most of the objective.

The coupling sweeps give this distinction physical context. On the unfrustrated ladders four-body contributions grow towards the rung-singlet regime. With diagonal frustration the redistribution takes place over a narrower interval, where the singlet gap dips and the rung correlations change sign. The ladder data are consistent with competition between the Haldane and rung-singlet regimes \cite{HS10,KLS08}. The three ladder lengths give insufficient leverage to infer the thermodynamic gap law. On the $3\times4$ cluster the corresponding response involves a different redistribution among locality sectors.

Operator type and position add information beyond support size. In the Hubbard calculation, density-dressed terms retain a substantial share as $U$ increases for the Jordan--Wigner ordering used here. In the spin lattices, strings that flip the four sites of an elementary plaquette carry disproportionate weight within the four-flip part of the potential. This enrichment concerns coefficients of the observable. Identifying a ring-exchange amplitude would require its projection onto a specified cyclic-exchange operator.

The distance is fixed by the states, whereas the attribution to sectors refers to a returned potential. Intersolver differences in $q_k$ reached $0.020$ on the $2\times4$ Heisenberg ladder and $0.033$ on the $2\times2$ Hubbard lattice, and varying the ADMM penalty changed $q_k$ by up to $0.07$ (Sec.~\ref{sec:robustness}). We examined the sensitivity of the two-body share to near-optimal potentials numerically at the frustrated point of the $2\times4$ ladder.

\section{Conclusions}
\label{sec:conclusions}

Resolving the quantum Kantorovich potential by operator support shows which sectors carry the distinguishability of neighbouring many-body ground states. The most discriminating comparison in these data is the two-body share on the ladders. On the $2\times4$ ladder, every ground-state pair tested exceeds its sampled equal-fidelity random controls in this sector, although the combined two- and four-body shares can coincide within the observed ranges. The division of the response between two and four sites therefore carries information that grouping them discards.

At the frustrated point of the $2\times4$ ladder, numerical optimisation of the near-optimal two-body shares gave positive margins over the sampled random directions at both tolerances. The margin over local-bond controls changed sign as the tolerance increased (Sec.~\ref{sec:how-many}). On the $2\times6$ ladder, the ground-state share exceeded that of every sampled random direction at all four points for the observables returned by the distance solver.

\begin{acknowledgments}
A.A. was supported by a research visitor fellowship of the Institute of Mathematical Sciences (IMSc), Chennai. We thank IMSc for providing HPC resources (\texttt{nandaq} cluster).
\end{acknowledgments}

\section*{Data availability}
The data that support the findings of this study are openly available in Ref.~\cite{QW1code}. They comprise the tabulated numerical results of every coupling sweep, the solver comparison, the null-model results for the $2\times4$ and $2\times6$ ladders, and the singlet-sector gaps of the $2\times8$ ladder, together with the Python code used to generate the results and the figures. Every null-model state is fixed by the random seed recorded with the results and can be regenerated with the supplied scripts.

\section*{Conflicts of interest}
The authors declare no conflicts of interest.

\section*{AI use disclosure}
Anthropic's Claude Sonnet 5.5 model was used to lightly improve the language of the manuscript text, which the authors subsequently read thoroughly. No analysis was done using AI; all data are available as described in the Data availability statement \cite{QW1code}. The Python code for this project was developed with the same model under the authors' supervision and was read thoroughly by the authors, who take full responsibility for it.

\appendix

\begin{figure}[htbp]
\centering
\includegraphics[width=\columnwidth]{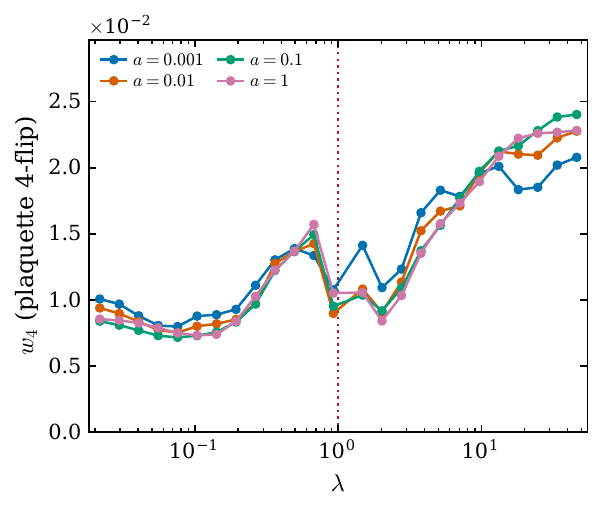}
\caption{Dependence of the plaquette weight $w_4^{\mathrm{plaq}}$ on the ADMM penalty $a$ for the $2\times4$ Heisenberg lattice at $J_2=0$; $a=0.01$ is the default, the other values were run on a grid of 25 pairs.}
\label{fig:admm-plaq}
\end{figure}

\begin{figure*}[tb]
\centering
\includegraphics[width=0.325\textwidth]{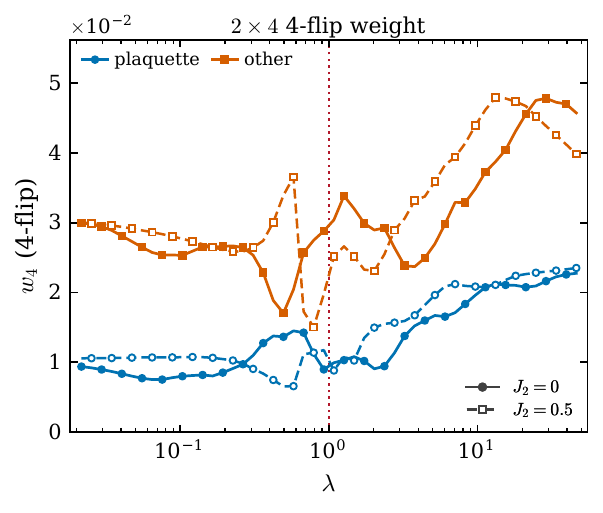}
\includegraphics[width=0.33\textwidth]{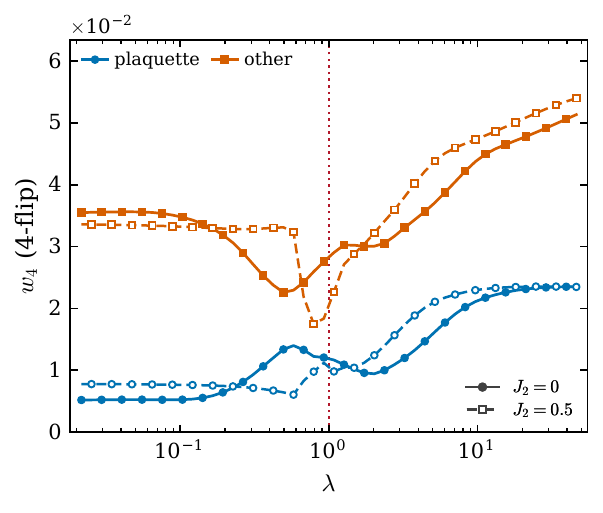}
\includegraphics[width=0.33\textwidth]{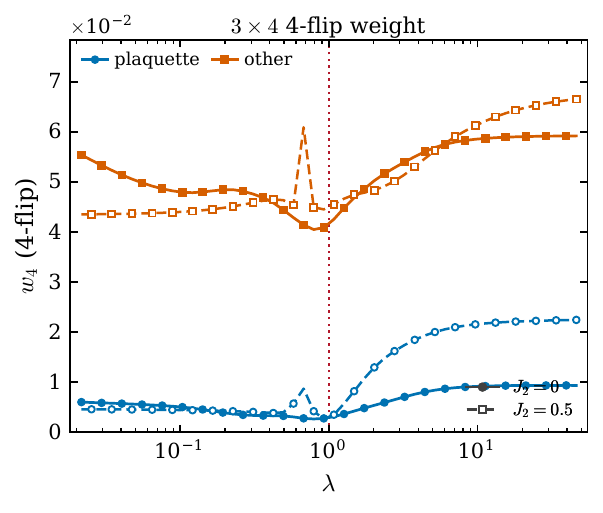}
\caption{Plaquette weight $w_4^{\mathrm{plaq}}$ (sum of $|c_{\bm\alpha}|^2$ over the eight strings of every plaquette, divided by the traceless QKP norm) and the weight of all other four-flip strings, for $J_2=0$ and $J_2=0.5$; $w_4^{\mathrm{plaq}}+w_4^{\mathrm{other}}$ is the four-flip part of $w_4$. Plaquette strings are $24$ of $560$ four-flip strings ($4.3\%$) in $2\times4$ (left), $40$ of $3960$ ($1.0\%$) in $2\times6$ (middle), and $48$ of $3960$ ($1.2\%$) in $3\times4$ (right).}
\label{fig:gab-extra}
\end{figure*}

\begin{figure*}[tb]
    \centering
    \includegraphics[width=0.33\textwidth]{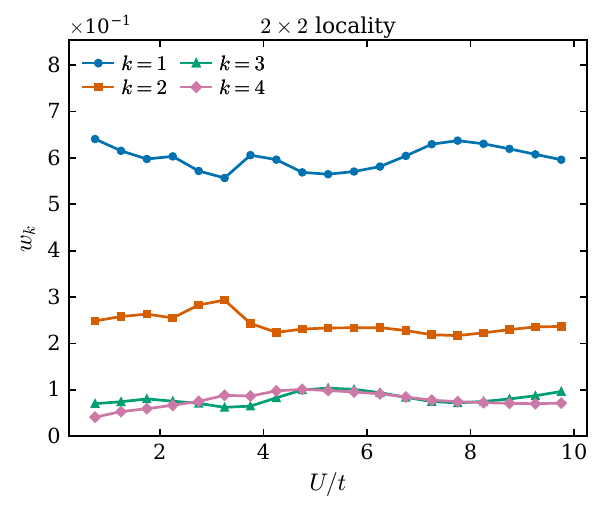}
    \includegraphics[width=0.66\textwidth]{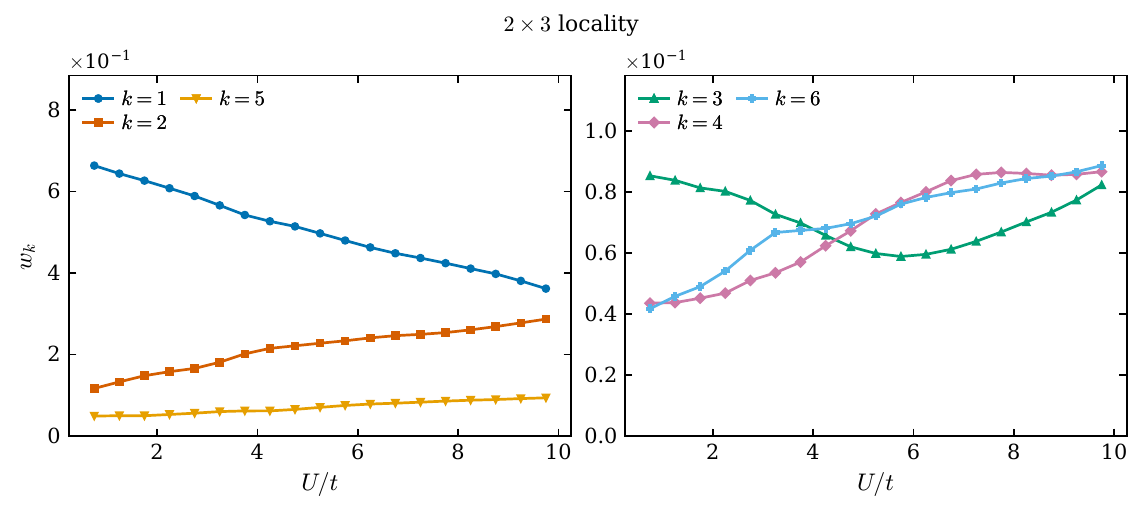}
    \caption{Locality weights $w_k$ of the QKP for the $2\times2$ and $2\times3$ Hubbard lattices. Odd localities do not vanish, because density and density-dressed operators acting on an odd number of sites contribute.}
    \label{fig:all-local-hub}
\end{figure*}

\splitbegin{fig:all-local-heis}
\begin{figure}[tb]
\centering
\includegraphics[width=0.9\columnwidth]{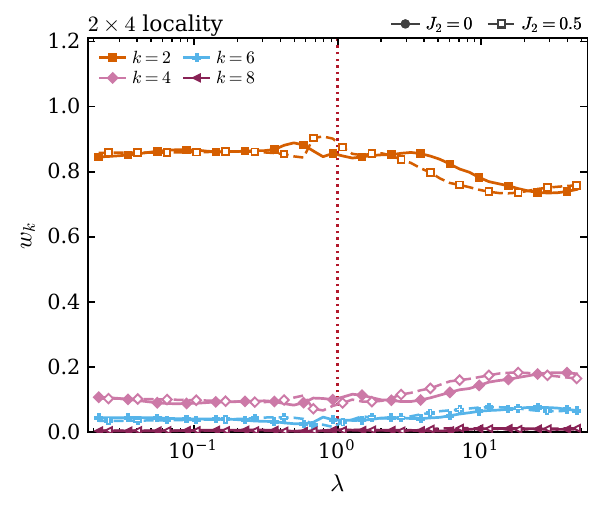}
\scaption{Locality weights $w_k$ of the QKP for the $2\times4$ Heisenberg lattice, $J_2=0$ (filled) and $J_2=0.5$ (open). Two-body operators dominate on all lattices, followed by four-body operators. The weights vary most around $\lambda\approx1$ for $J_2=0$ and around the frustrated maximum of $\Wone$ for $J_2=0.5$ (cf. Fig.~\ref{fig:how-much-heis}).}
\end{figure}
\begin{figure*}[tb]
\centering
\includegraphics[width=0.9\textwidth]{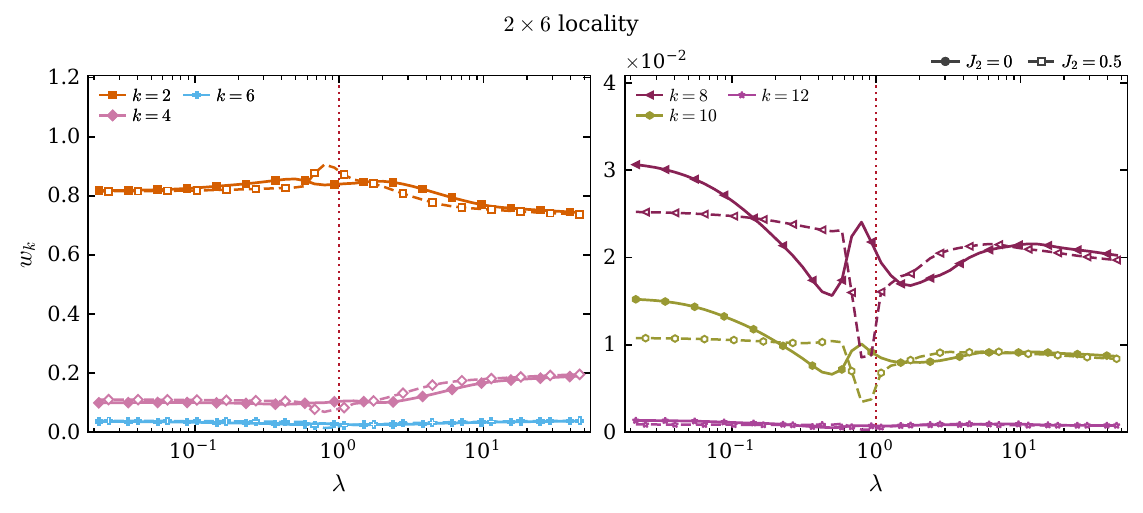}
\scaption{As Fig.~\ref{fig:all-local-heis}a, for the $2\times6$ Heisenberg lattice.}
\end{figure*}
\begin{figure*}[tb]
\centering
\includegraphics[width=0.9\textwidth]{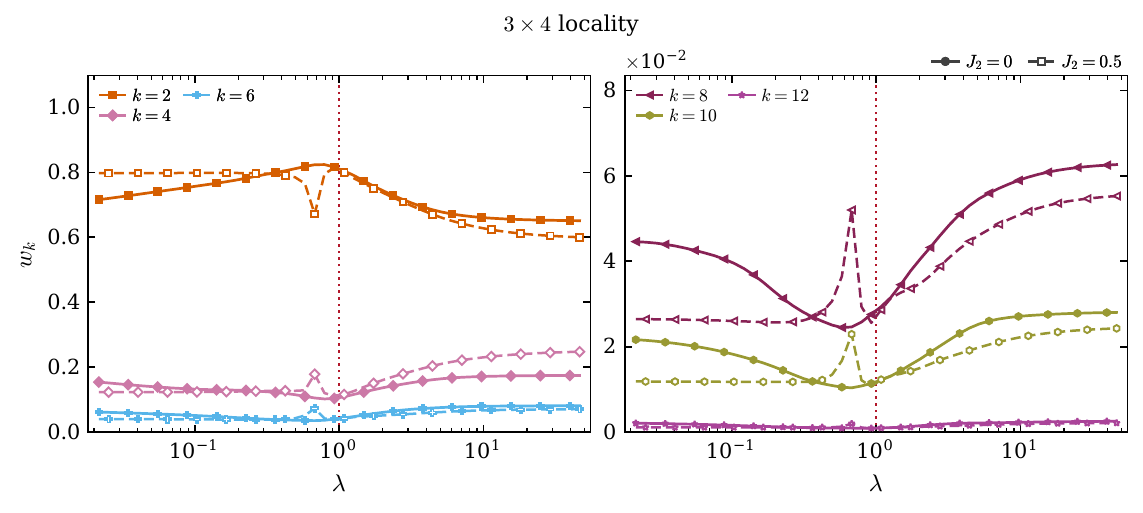}
\scaption{As Fig.~\ref{fig:all-local-heis}a, for the $3\times4$ Heisenberg lattice.}
\end{figure*}
\splitend

\section{Models, encodings and lattices}
\label{sec:appendix-A}

In the Heisenberg lattices the sites are numbered $s=rC+c$ ($r$ the row, $c$ the column) with open boundaries. Horizontal bonds are $(s,s+1)$ within a row, vertical bonds are $(s,s+C)$, and the $J_2$ couplings are the two diagonals $(s,s+C+1)$ and $(s+1,s+C)$ of every elementary plaquette; no other next-nearest-neighbour bonds are included. A pair of sites is classified as NN-$x$, NN-$y$, diagonal, or far by its row and column distance $(\Delta r,\Delta c)=(0,1)$, $(1,0)$, $(1,1)$, or otherwise; these classes define the sub-categories of the two-flip sector. The singlet block is built from permutation operators through $\mathbf S_i\cdot\mathbf S_j=\tfrac12P_{ij}-\tfrac14$ in the Young orthogonal basis. The $\lambda$ grid is symmetric about $\lambda=1$ on a logarithmic scale, so the isotropic point is a grid node, and the QKP of a pair is plotted at the geometric midpoint $\sqrt{\lambda_i\lambda_{i+1}}$.

For the Hubbard lattices the qubit index is $q=2\,\mathrm{site}+\mathrm{spin}$ with $\mathrm{site}=2\,\mathrm{column}+\mathrm{row}$, and $c_q=Z_0\cdots Z_{q-1}\,\ket{0}\!\bra{1}_q$. A hop between sites that are not adjacent in this ordering therefore carries Pauli-$Z$ strings on the intermediate sites. Only strings that conserve fermion parity and contain an even number of $Y$ factors appear. The half-filled sectors have dimension $36$ ($2\times2$) and $400$ ($2\times3$). The dual space is the full Fock space, of dimension $4^N$, because the erase map of a site does not preserve particle number; only $\rho_i$ and $\rho_{i+1}$ live in the half-filled sector.

\section{The \texorpdfstring{$\Wone$}{W1} semidefinite program}
\label{sec:appendix-B}

\emph{Local form of the constraint.} With the DMTL normalisation, $\|A\|_L\le1$ is equivalent to the existence, for every site $s$, of an operator $A^{(s)}$ on the other sites with $\|A-\id_s\otimes A^{(s)}\|_\infty\le\tfrac12$ \cite{DMTL21}. This is the form used by the ADMM solver.

\emph{Site-erase maps.} Let $\mathcal E_s(X)=(\id_s/d_s)\otimes\Tr_sX$, with $d_s=2$ for a spin and $d_s=4$ for a Hubbard site. The maps $\mathcal E_s$ are commuting projectors, and $W=\sum_s(1-\mathcal E_s)$ is diagonal in the Pauli basis, with eigenvalue equal to the number of sites on which a string acts nontrivially (for Hubbard, counting the Jordan--Wigner strings). Applying $W^{-1}$ is therefore a division by this number in the Pauli basis. We apply it directly in the dense Pauli basis for the $2\times2$ Hubbard lattice, as a polynomial in the commuting projectors $\mathcal E_s$ for the $2\times3$ Hubbard lattice, and by a conjugate-gradient solve on the SU(2) blocks (relative residual $10^{-9}$) for the Heisenberg lattices.

\emph{Iteration.} The objective is scaled by $\|\Delta\rho_i\|_F$ and rescaled at the end. One iteration, with dual operator $X$, site copies $Y_s$ and scaled multipliers $u_s$, consists of: (i) solve $WX=\Delta\rho_i/(a\|\Delta\rho_i\|_F)+\sum_s(Y_s-\mathcal E_sY_s)$ with $Y_s=z_s-u_s$; (ii) form $L_s=(X-\mathcal E_sX)+\mathcal E_sY_s$ and over-relax, $\hat L_s=1.6\,L_s-0.6\,z_s$; (iii) set $z_s$ to $\hat L_s+u_s$ with its eigenvalues clipped to $[-\tfrac12,\tfrac12]$, and update $u_s\leftarrow u_s+\hat L_s-z_s$. The clip is the most expensive step; it is performed per charge block for Hubbard and per total-spin block for Heisenberg, independently for every site copy. Every ten iterations the value $\Tr[\Delta\rho_iX]/\max(1,2\max_s\|L_s\|_\infty)$ is recorded.

\emph{Feasibility scaling.} The returned operator is $X/\max(1,2\max_s\|L_s\|_\infty)$. It satisfies the Lipschitz constraint, so the associated value is a rigorous lower bound on $\Wone$. For the pairs checked with the interior-point solver (Sec.~\ref{sec:robustness}) it agrees with the certified interval of that solver; for the other pairs no upper bound is computed.

\emph{Validation.} The block and compressed operators, the site-erase maps and the Pauli transform are checked against dense matrices on small lattices. The block ground states are compared with dense exact diagonalisation (energy, gap and expectation values), and the Pauli expansion of the Hubbard Hamiltonian is verified to be real, parity-conserving and block diagonal in the charge sectors. For the $2\times2$ Hubbard lattice, $\Wone$ for the pair $U=2\to3$ is also compared with an independent SU(2)$\times$SU(2)-block code. Every sweep reports the number of converged pairs and, for the Heisenberg lattices, the largest odd-$k$ weight of $\Delta\rho$ and of the QKP, which must vanish for singlet ground states.

\emph{Independent interior-point solver.} The same dual problem was also assembled directly in the conic form of the solver Clarabel, with $A$ and $B_s$ real symmetric and block diagonal in the conserved charge. Where $\Delta\rho_i$ is invariant under the global spin flip or a lattice reflection, $A$ is constrained to be invariant and only one site per orbit is constrained; both reductions are exact by twirling, since the symmetries act by on-site unitaries or site permutations. The solver returns the primal value and a dual bound, whose agreement is given in Sec.~\ref{sec:robustness}, and we checked separately that the Lipschitz constant of the returned observable equals one. On product states the code reproduces the Hamming distance.

\section{Pauli transform, locality and plaquette data}
\label{sec:appendix-C}

\emph{Spin lattices.} The Pauli coordinates of a dense real operator are obtained with a real transform in which $Y$ is represented by $\ket{0}\!\bra{1}-\ket{1}\!\bra{0}$, and the sign $(-1)^{\#Y/2}$ is applied afterwards. Strings with an odd number of $Y$ factors and the identity are masked, and the weights are binned by locality and flip category; closure, $\sum_{\mathrm{class}}w_{k,\mathrm{class}}=w_k$, is verified. Odd-$k$ weights vanish for singlets: the singlet is invariant under global $\pi$ rotations about $x$, $y$ and $z$, and a string with an even number of $Y$ factors and odd $k$ changes sign under at least one of them. The dense Pauli tensor requires $4^N$ numbers, which limits the Pauli diagnostics to $N\le12$; the dual solver in the SU(2) blocks does not have this limit. Figures~\ref{fig:all-local-hub} and \ref{fig:all-local-heis}a--c show $w_k$ for all lattices.

\emph{Hubbard lattices.} The locality $k$ of a string is the number of sites with a flip or with a density factor. The number of sites touched including the Jordan--Wigner strings, $k_{\mathrm{JW}}$, is the quantity relevant to the erase maps and is stored separately; a hop across a skipped site has $k=2$ and $k_{\mathrm{JW}}=3$. For the $2\times3$ lattice the Pauli coefficients are not obtained from a dense $4^{N_q}$ array. Instead, a string is labelled by a flip mask $x$ and a phase mask $z$; for each charge-allowed $x$, only the diagonal $A[j,j\oplus x]$ is read from the compressed operator, and one fast Walsh--Hadamard transform gives the coefficients for all $z$. The result agrees with the dense transform (checked up to 12 qubits). Classes with total weight below $10^{-6}$ are discarded.

\emph{Plaquette data, $2\times4$.} The plaquette share of the four-flip weight is $22.6$--$44.5\%$ for $J_2=0$ and $15.3$--$43.1\%$ for $J_2=0.5$ [Fig.~\ref{fig:gab-extra}, left]. The end--end correlation $G_{13}$ peaks at $8.1\times10^{-4}$ near $\lambda\approx0.6$ ($8.0\times10^{-4}$ near $\lambda\approx0.8$ for $J_2=0.5$) and falls below $10^{-5}$ for $\lambda>2.0$ ($\lambda>5.2$). The nearest-neighbour correlation $G_{12}$ changes sign $7$ times for $J_2=0$ and $6$ times for $J_2=0.5$. It is negative at $27$ and $34$ of the $50$ points, respectively, and has extreme values $+2.1\times10^{-4}$ and $-3.9\times10^{-4}$ ($+3.9\times10^{-4}$ and $-4.9\times10^{-4}$ for $J_2=0.5$).

\emph{Plaquette data, $2\times6$.} For $J_2=0$ the plaquette share at five reference points ($\lambda=0.0216$, $0.141$, $1.08$, $7.07$, $46.2$) is $0.127$, $0.141$, $0.287$, $0.320$, $0.314$ (range $0.127$--$0.379$), with $w_4^{\mathrm{plaq}}=0.0052$, $0.0055$, $0.0117$, $0.0191$, $0.0235$. For $J_2=0.5$ it is $0.188$--$0.326$ at these points (range $0.157$--$0.379$).
At $\lambda\approx46$ the end, second and centre plaquette variances are $6.8\times10^{-3}$, $1.6\times10^{-3}$ and $3.1\times10^{-3}$ for $J_2=0$; the end variance has its maximum $7.4\times10^{-3}$ near $\lambda\approx10$. At $\lambda\approx0.02$ the second-plaquette variance is $2.8\times10^{-4}$ for $J_2=0$ and $4.8\times10^{-5}$ for $J_2=0.5$. At distance 2, $G_{(0,0)(0,2)}$ peaks at $3.9\times10^{-4}$ near $\lambda\approx0.9$ ($4.0\times10^{-4}$ near $0.8$ for $J_2=0.5$) and $G_{(0,1)(0,3)}$ at $3.7\times10^{-4}$ near $0.9$ ($4.1\times10^{-4}$ for $J_2=0.5$). The end--neighbour pair $G_{(0,0)(0,1)}$ has maximum $+3.4\times10^{-4}$ near $\lambda\approx2.0$, minimum $-1.1\times10^{-4}$ near $0.6$ and $2$ sign changes for $J_2=0$. The interior neighbour pair $G_{(0,1)(0,2)}$ has maximum $+2.2\times10^{-4}$ near $2.8$, minimum $-1.3\times10^{-4}$ near $1.1$ and $5$ sign changes. At distance 3, $G_{(0,0)(0,3)}$ is of order $\pm10^{-5}$ (minimum $-1.6\times10^{-5}$ near $\lambda\approx0.5$). At distance 4, $G_{(0,0)(0,4)}$ has maximum $+3.5\times10^{-5}$ near $0.5$ and is close to zero for $\lambda>2$.

\emph{Plaquette data, $3\times4$.} For $J_2=0$ the plaquette share at the five reference points is $0.098$, $0.086$, $0.068$, $0.133$, $0.136$ (range $0.061$--$0.136$), with $w_4^{\mathrm{plaq}}=0.0060$, $0.0045$, $0.0031$, $0.0089$, $0.0093$. For $J_2=0.5$ the share reaches $0.262$ and $0.252$ at $\lambda\approx7$ and $46$ (range $0.055$--$0.263$), with $w_4^{\mathrm{plaq}}=0.0210$ and $0.0224$ there. The enrichment over the string fraction is $5$--$22$ times. The corner-plaquette variance is $9.0\times10^{-4}$ at $\lambda\approx0.02$, has a minimum of $1.7\times10^{-4}$ near $0.6$, and is $2.0\times10^{-3}$ at $\lambda\approx46$ for $J_2=0$ ($4.1\times10^{-3}$ for $J_2=0.5$). The middle-column variance is $1.1\times10^{-4}$ at $\lambda\approx0.02$, with maximum $3.9\times10^{-4}$ near $0.6$. For $J_2=0$, the horizontal neighbour pair $G_{(0,0)(0,1)}$ has maximum $7.4\times10^{-5}$ near $\lambda\approx0.8$ and one sign change ($-1.3\times10^{-5}$ at $\lambda\approx7$). The horizontal distance-2 pair $G_{(0,0)(0,2)}$ is positive and decreases monotonically from about $8\times10^{-5}$ to $5.5\times10^{-7}$. The vertical pair $G_{(0,0)(1,0)}$ has maximum $+1.3\times10^{-4}$ near $1.1$ and minimum $-8.3\times10^{-5}$ near $6$. The diagonal pair $G_{(0,0)(1,1)}$ is positive with maximum $4\times10^{-5}$ near $1.1$, and the opposite pair $G_{(0,0)(1,2)}$ is $2.9\times10^{-5}$ there. For $J_2=0.5$ the vertical correlation has minima $-3.1\times10^{-4}$ near $\lambda\approx2.8$ and $-2.0\times10^{-4}$ near $7$; the horizontal neighbour correlation stays positive at large $\lambda$ ($+4.5\times10^{-5}$) with $4$ sign changes in total; and the diagonal correlation is negative at large $\lambda$ (about $-5\times10^{-5}$, minimum $-6.1\times10^{-5}$ near $4.4$).

\section{Operator-class resolved weights}
\label{sec:appendix-D}

\begin{figure*}[htbp]
\centering
\includegraphics[width=\textwidth]{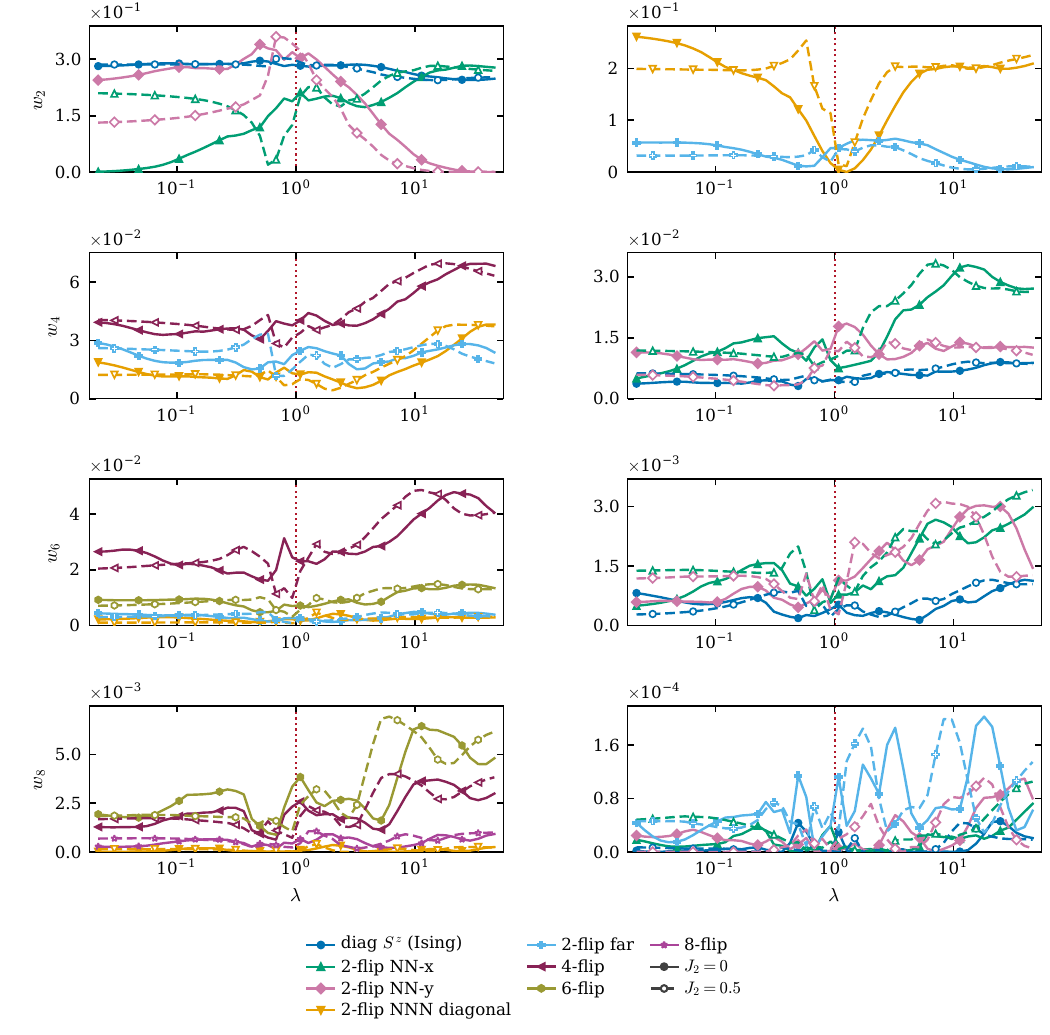}
\caption{Category-resolved locality weights $w_k$ of the QKP for the $2\times4$ Heisenberg lattice, $k=2,4,6,8$, $J_2=0$ (filled) and $J_2=0.5$ (open). Some categories carry nearly constant weight; others change around the isotropic point ($\lambda=1$, dotted). The $k=8$ weights are at the level of the optimiser tolerance and are not interpreted. Each row is one $k$ (vertical label $w_k$); the categories of a row are split over panels by magnitude, each panel with its own vertical scale. One legend (below) serves all panels: the colour and marker of a category are the same in every row.}
\label{fig:all-ops-2x4-heis}
\end{figure*}

\begin{figure*}[htbp]
\centering
\includegraphics[width=\textwidth]{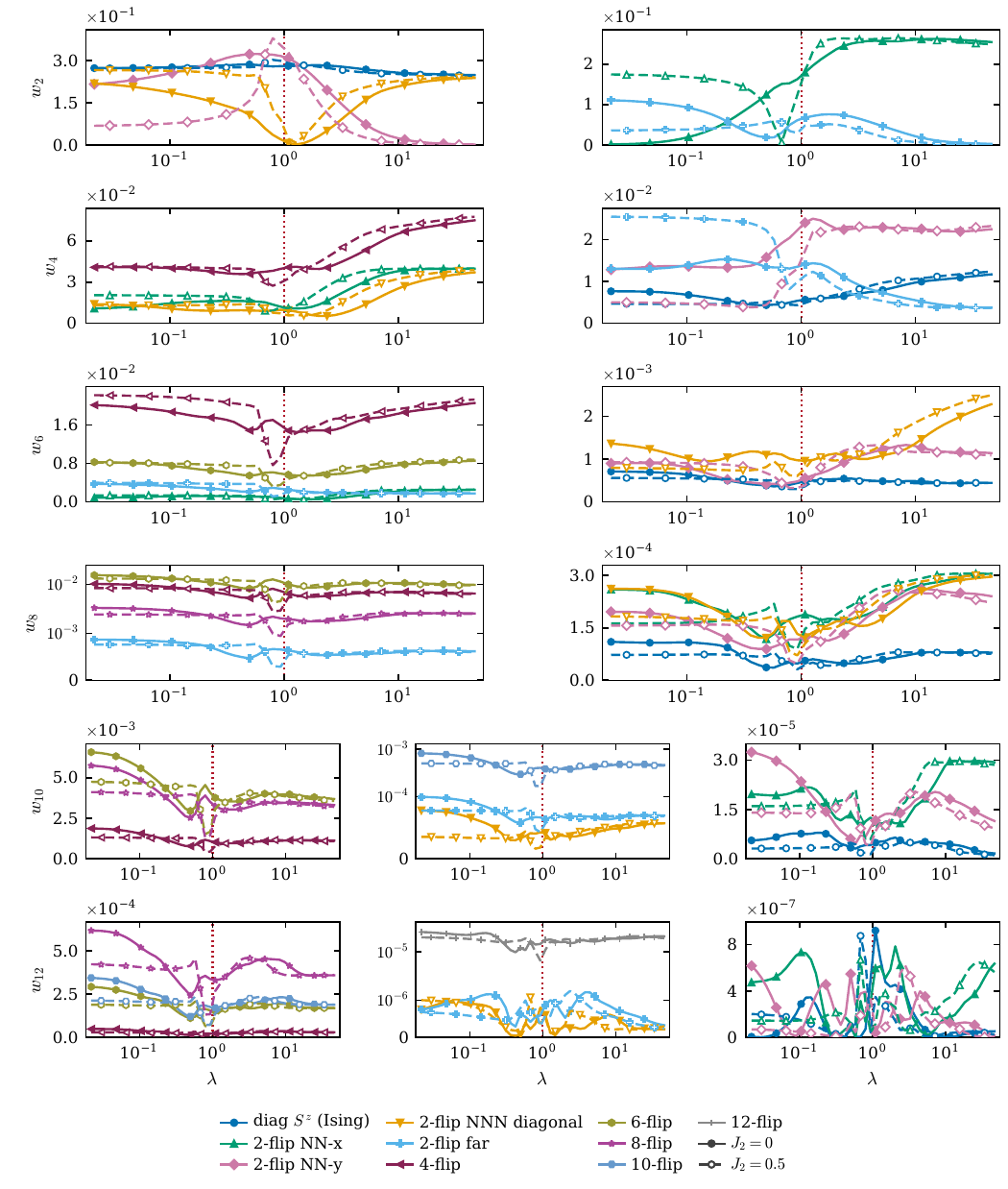}
\caption{Category-resolved locality weights $w_k$ of the QKP for the $2\times6$ Heisenberg lattice, $k=2,\dots,12$, $J_2=0$ (filled) and $J_2=0.5$ (open). Each row is one $k$ (vertical label $w_k$); the categories of a row are split over panels by magnitude, each panel with its own vertical scale. One legend (below) serves all panels: the colour and marker of a category are the same in every row.}
\label{fig:all-ops-2x6-heis}
\end{figure*}

\begin{figure*}[htbp]
\centering
\includegraphics[width=\textwidth]{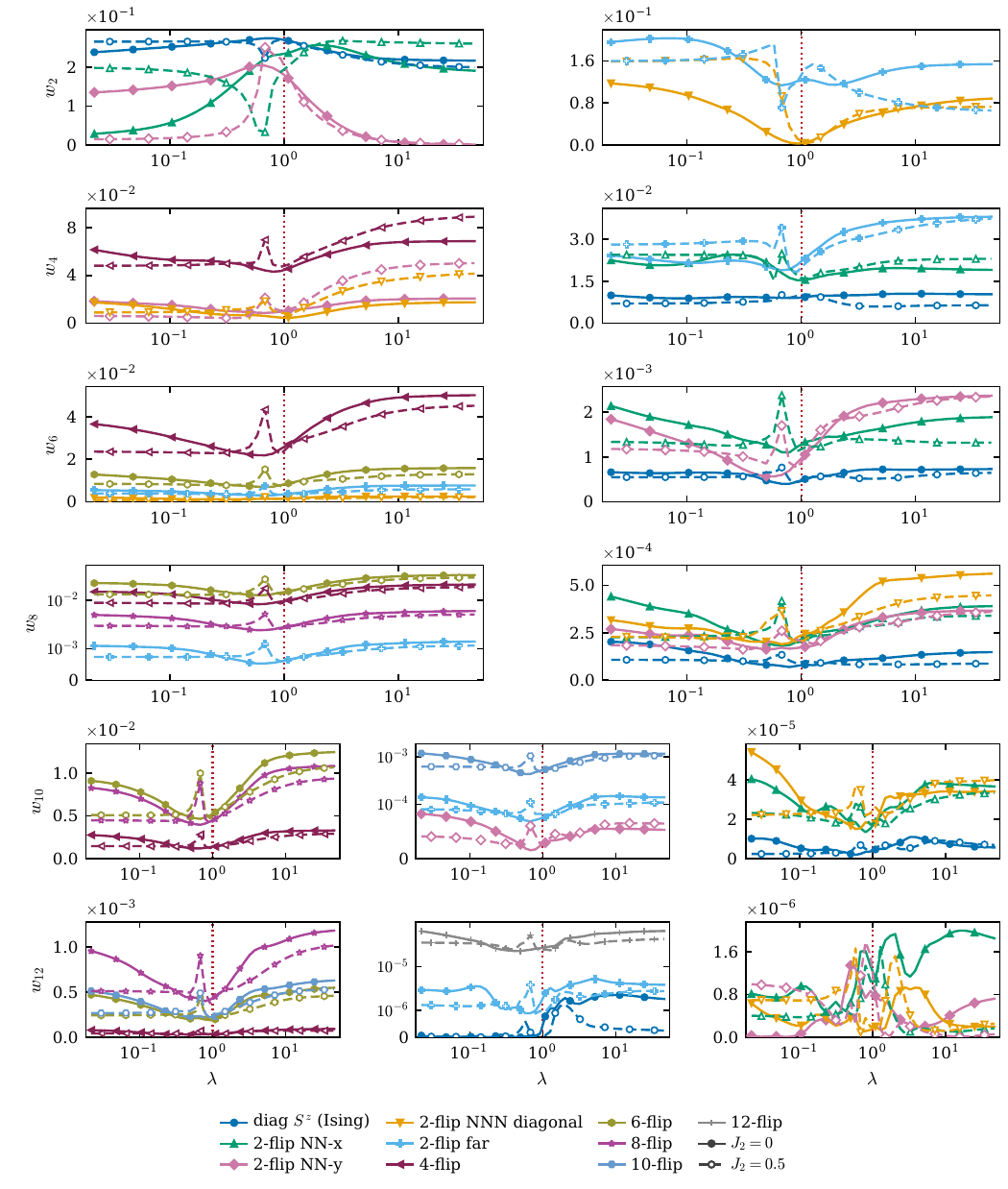}
\caption{Category-resolved locality weights $w_k$ of the QKP for the $3\times4$ Heisenberg lattice, $k=2,\dots,12$, $J_2=0$ (filled) and $J_2=0.5$ (open). The $k=10$ weights are at the level of the optimiser tolerance and are not interpreted. Each row is one $k$ (vertical label $w_k$); the categories of a row are split over panels by magnitude, each panel with its own vertical scale. One legend (below) serves all panels: the colour and marker of a category are the same in every row.}
\label{fig:all-ops-3x4-heis}
\end{figure*}

\begin{figure*}[htbp]
\centering
\includegraphics[width=\textwidth]{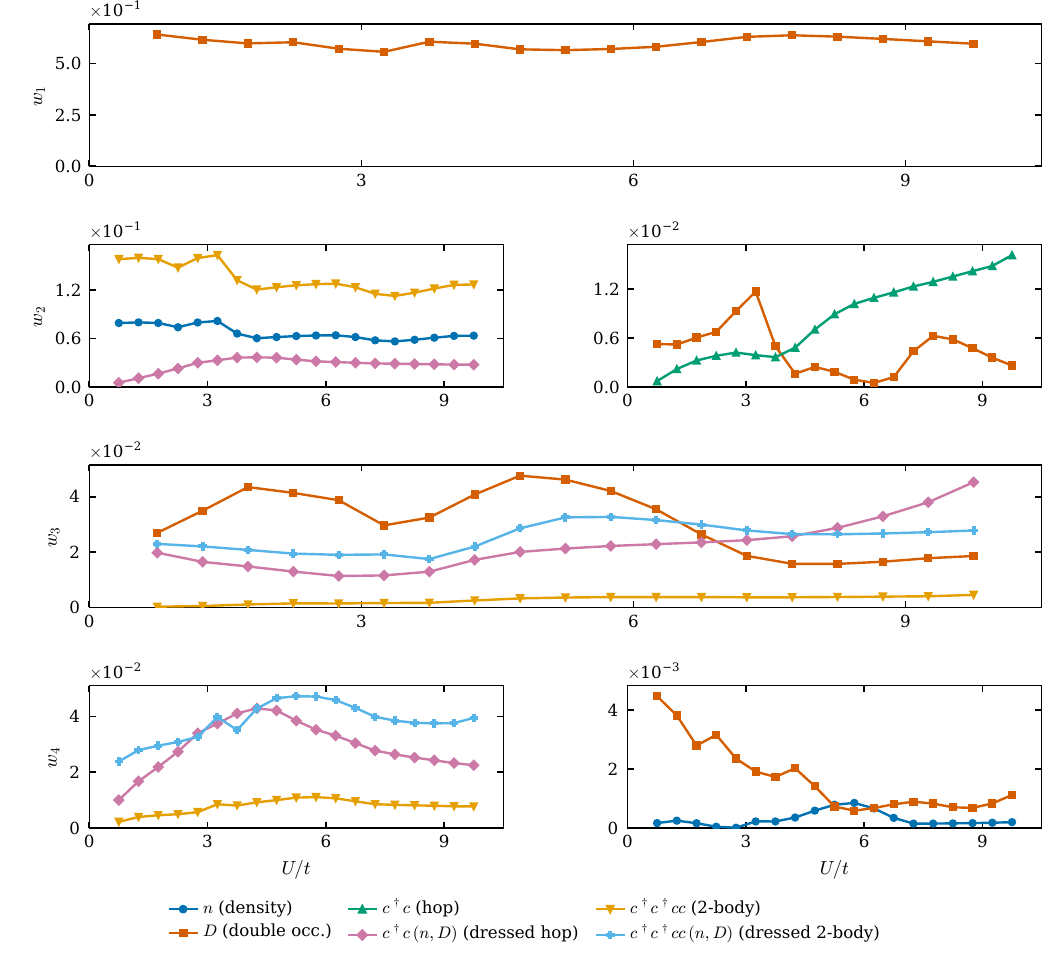}
\caption{Class-resolved locality weights $w_k$ of the QKP for the $2\times2$ Hubbard lattice, $k=1,\dots,4$, versus $U/t$. Each row is one $k$, split over panels by magnitude with separate vertical scales; one legend (below) serves all panels.}
\label{fig:all-ops-2x2-hub}
\end{figure*}

\begin{figure*}[htbp]
\centering
\includegraphics[width=\textwidth]{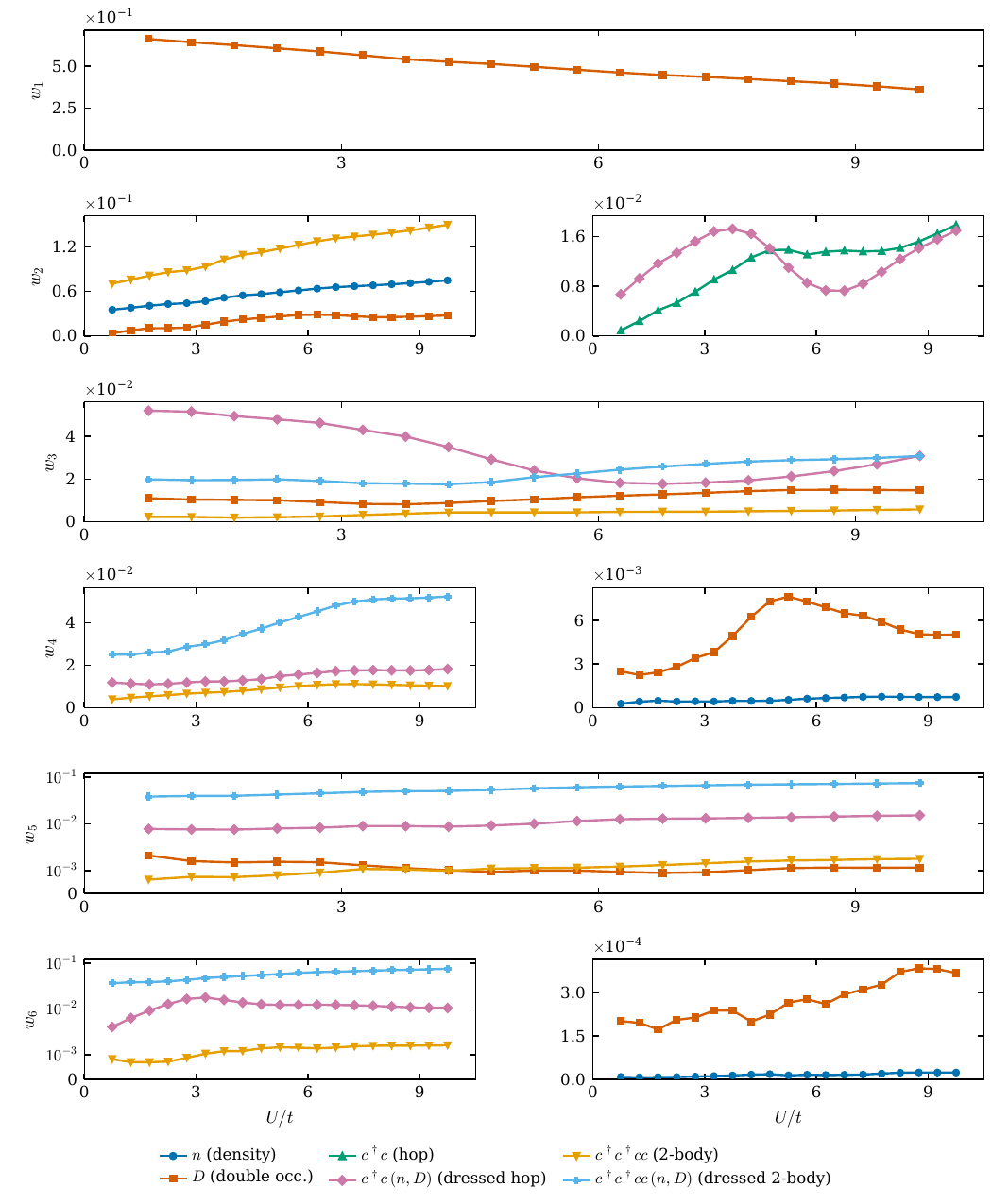}
\caption{Class-resolved locality weights $w_k$ of the QKP for the $2\times3$ Hubbard lattice, $k=1,\dots,6$, versus $U/t$. A few classes carry most of the weight in each sector. Each row is one $k$, split over panels by magnitude with separate vertical scales; one legend (below) serves all panels.}
\label{fig:all-ops-2x3-hub}
\end{figure*}

Figures~\ref{fig:all-ops-2x4-heis}--\ref{fig:all-ops-2x3-hub} resolve each locality sector of the QKP into the spin-flip categories (Heisenberg) and fermionic operator classes (Hubbard) of Sec.~\ref{sec:types}. Weights below $10^{-4}$ are at the level of the operator tolerance and are shown for completeness only.


\section{Locality-resolved distances and null-model values}
\label{sec:appendix-E}

\begin{figure*}[htbp]
    \centering
    \includegraphics[width=0.9\textwidth]{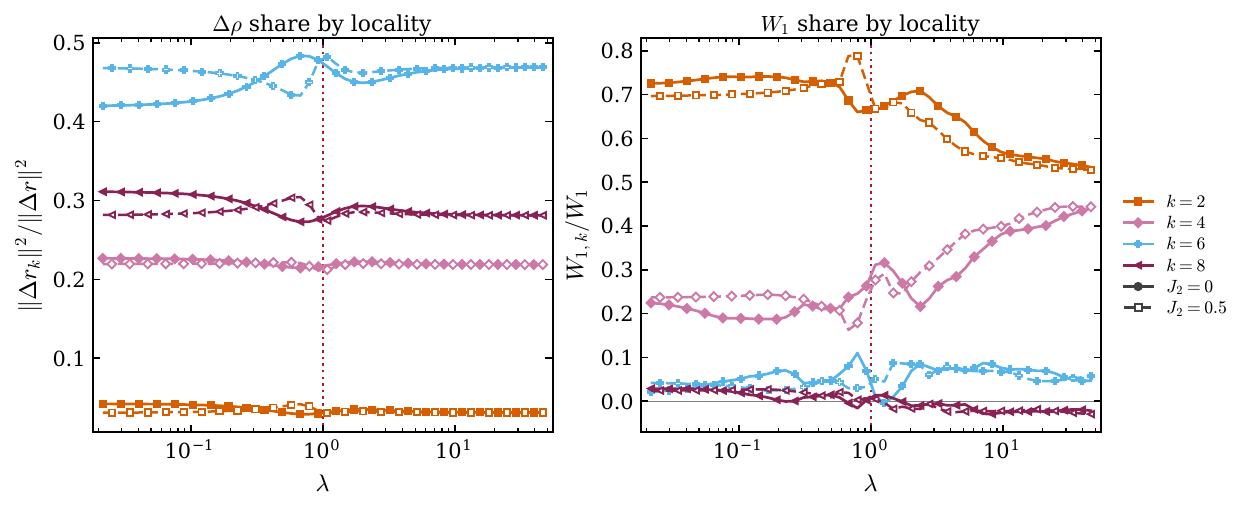}
    \caption{$d_k$ (left) and $q_k$ (right) for the $2\times4$ Heisenberg lattice, $J_2=0$ (filled) and $J_2=0.5$ (open).}
    \label{fig:dkqk-2x4}
\end{figure*}

\begin{figure*}[htbp]
    \centering
    \includegraphics[width=0.9\textwidth]{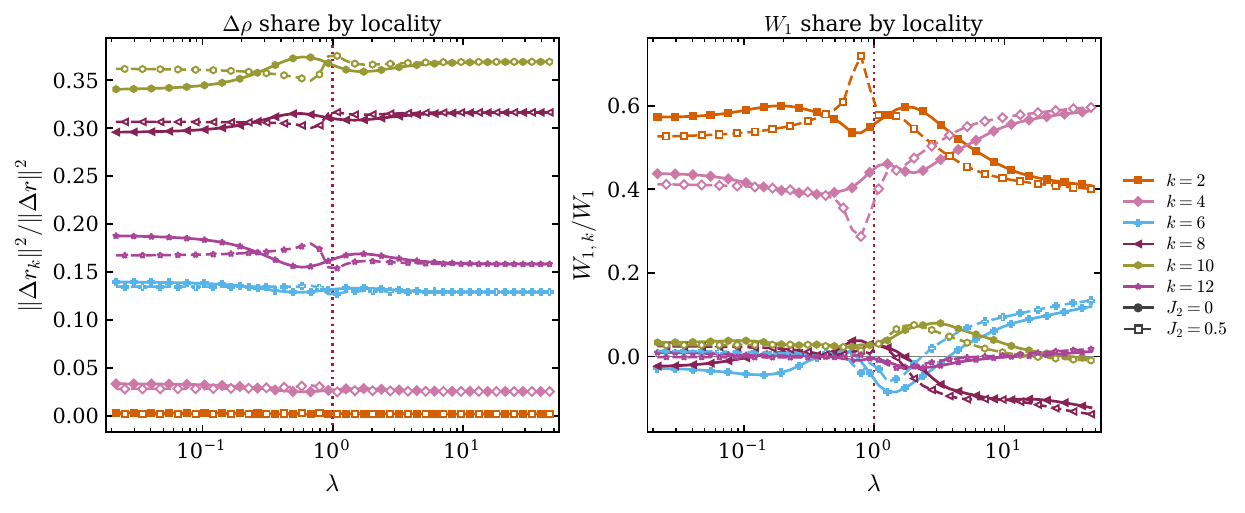}
    \caption{$d_k$ (left) and $q_k$ (right) for the $2\times6$ Heisenberg lattice, $J_2=0$ (filled) and $J_2=0.5$ (open).}
    \label{fig:dkqk-2x6}
\end{figure*}

\begin{figure*}[htbp]
    \centering
    \includegraphics[width=0.9\textwidth]{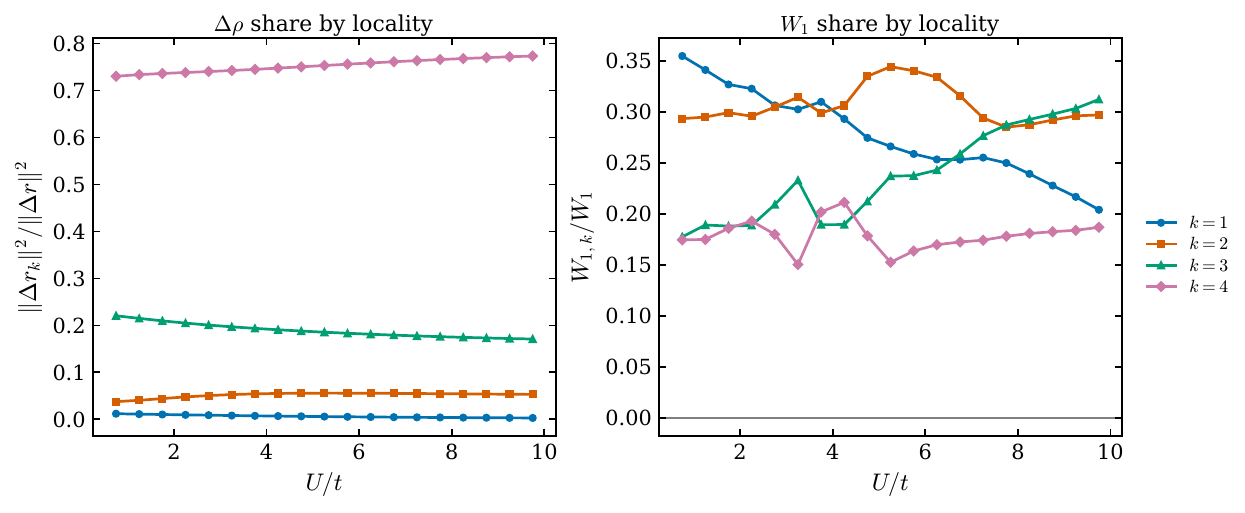}
    \caption{$d_k$ (left) and $q_k$ (right) for the $2\times2$ Hubbard lattice.}
    \label{fig:dkqk-2x2}
\end{figure*}

Figures~\ref{fig:dkqk-2x4}--\ref{fig:dkqk-2x2} show $d_k$ and $q_k$ for the $2\times4$ and $2\times6$ Heisenberg and the $2\times2$ Hubbard lattices, in the format of Fig.~\ref{fig:how-many}. The inversion of the two hierarchies is the same as in the main text. In the $2\times2$ Hubbard lattice $q_k$ shows small point-to-point fluctuations between $U\approx3$ and $U\approx5$. Both solvers reproduce these small fluctuations, which fall below the level we interpret. Figure~\ref{fig:admm-plaq} shows the dependence of the plaquette weight on the ADMM penalty. Tables~\ref{tab:null} and~\ref{tab:null2x6} list the seeded null-model values underlying Figs.~\ref{fig:null} and~\ref{fig:null2x6}.


\begin{table*}
\caption{Seeded null model of Fig.~\ref{fig:null} for the $2\times4$ lattice at the four points of the sweeps. Each pair has the same fidelity $F$: the ground-state pair (one realisation), a partner generated by a random local bond operator, and a random partner in the same symmetry sector (three realisations each). Shown are the mean $\Wone$, the two-body share $q_2$ (mean, with the range over realisations in brackets), the mean four-body share $q_4$, and the mean two-body share $d_2$ of $\|\Delta\rho\|_F^2$.}
\label{tab:null}
\begin{ruledtabular}
\begin{tabular}{llcccccc}
Point & Change & $F$ & $\Wone$ & $q_2$ & range of $q_2$ & $q_4$ & $d_2$\\
\hline
$J_2=0$, $\lambda=0.04$ & ground-state pair & 1.0000 & 0.0164 & 0.74 & -- & 0.20 & 0.042\\
 & local generator & 1.0000 & 0.0162 & 0.67 & [0.56, 0.76] & 0.26 & 0.038\\
 & random direction & 1.0000 & 0.0147 & 0.36 & [0.22, 0.44] & 0.58 & 0.018\\
\hline
$J_2=0$, $\lambda=0.14$ & ground-state pair & 0.9998 & 0.0635 & 0.74 & -- & 0.19 & 0.040\\
 & local generator & 0.9998 & 0.0646 & 0.72 & [0.68, 0.76] & 0.25 & 0.039\\
 & random direction & 0.9998 & 0.0538 & 0.25 & [0.10, 0.40] & 0.70 & 0.010\\
\hline
$J_2=0$, $\lambda=1.08$ & ground-state pair & 0.9965 & 0.2728 & 0.67 & -- & 0.31 & 0.031\\
 & local generator & 0.9965 & 0.2551 & 0.54 & [0.45, 0.65] & 0.40 & 0.027\\
 & random direction & 0.9965 & 0.2413 & 0.30 & [0.14, 0.42] & 0.61 & 0.013\\
\hline
$J_2=0.5$, $\lambda=0.79$ & ground-state pair & 0.9628 & 0.9442 & 0.78 & -- & 0.19 & 0.039\\
 & local generator & 0.9628 & 0.8920 & 0.63 & [0.61, 0.65] & 0.32 & 0.034\\
 & random direction & 0.9628 & 0.7875 & 0.33 & [0.30, 0.39] & 0.54 & 0.011\\
\end{tabular}
\end{ruledtabular}
\end{table*}

\begin{table*}
\caption{Seeded null model for the $2\times6$ Heisenberg ladder, see Table~\ref{tab:null} for the $2\times4$ ladder (three realisations per null type).}
\label{tab:null2x6}
\begin{ruledtabular}
\begin{tabular}{llcccccc}
Point & Change & $F$ & $\Wone$ & $q_2$ & range of $q_2$ & $q_4$ & $d_2$\\
\hline
$J_2=0$, $\lambda=0.04$ & ground-state pair & 1.0000 & 0.0293 & 0.57 & -- & 0.43 & 0.0031\\
 & local generator & 1.0000 & 0.0290 & 0.55 & [0.52, 0.58] & 0.42 & 0.0027\\
 & random direction & 1.0000 & 0.0226 & 0.09 & [0.05, 0.13] & 0.41 & 0.0003\\
\hline
$J_2=0$, $\lambda=0.14$ & ground-state pair & 0.9996 & 0.1122 & 0.60 & -- & 0.41 & 0.0029\\
 & local generator & 0.9996 & 0.1015 & 0.37 & [0.19, 0.46] & 0.48 & 0.0016\\
 & random direction & 0.9996 & 0.0854 & 0.06 & [0.06, 0.07] & 0.38 & 0.0002\\
\hline
$J_2=0$, $\lambda=1.08$ & ground-state pair & 0.9951 & 0.4043 & 0.56 & -- & 0.46 & 0.0021\\
 & local generator & 0.9951 & 0.3521 & 0.42 & [0.40, 0.47] & 0.45 & 0.0017\\
 & random direction & 0.9951 & 0.3260 & 0.10 & [0.06, 0.13] & 0.44 & 0.0003\\
\hline
$J_2=0.5$, $\lambda=0.79$ & ground-state pair & 0.9121 & 1.8237 & 0.72 & -- & 0.29 & 0.0030\\
 & local generator & 0.9121 & 1.6216 & 0.57 & [0.47, 0.63] & 0.34 & 0.0022\\
 & random direction & 0.9121 & 1.5035 & 0.23 & [0.21, 0.25] & 0.37 & 0.0006\\
\end{tabular}
\end{ruledtabular}
\end{table*}

\clearpage
\bibliographystyle{apsrev4-2}
\bibliography{ref}
\end{document}